\documentclass[11pt,a4paper]{article}
\usepackage[T1]{fontenc}
\usepackage{lmodern}
\usepackage[textwidth=152mm,textheight=235mm,centering]{geometry}
\usepackage{amsmath,amssymb,amsthm,booktabs,tabularx,microtype,tikz}
\usepackage[numbers,sort&compress]{natbib}
\usepackage{hyperref}
\definecolor{csdeep}{RGB}{26,55,80}
\definecolor{csgreen}{RGB}{5,96,92}
\hypersetup{
  pdftitle={Causal-Switch Quantum Automata and an Exact Parity Law},
  pdfauthor={Carlo Comin},
  pdfkeywords={Quantum finite automata, Quantum switch, Causal order, Quantum channel discrimination, Quantum memory},
  colorlinks=true,linkcolor=csdeep,citecolor=csgreen,urlcolor=csgreen,
  bookmarksnumbered=true
}
\theoremstyle{plain}
\newtheorem{theorem}{Theorem}
\newtheorem{lemma}{Lemma}
\newtheorem{proposition}{Proposition}
\newtheorem{corollary}{Corollary}
\theoremstyle{definition}
\newtheorem{definition}{Definition}
\newcommand{\tr}{\operatorname{Tr}}

\newcommand{\Qpair}{\mathcal Q}
\newcommand{\Tpair}{\mathcal T}

\title{\bfseries\LARGE Causal-Switch Quantum Automata\\[3pt]and an Exact Parity Law}
\author{Carlo Comin\\[3pt]\small
  \href{mailto:carlo.comin@scuola.istruzione.it}{\texttt{carlo.comin@scuola.istruzione.it}}}
\date{}

\begin{document}
\maketitle
\begin{abstract}
A stream of pairs of unknown quantum gates encodes a binary word.
A commuting pair represents zero and an anticommuting pair represents
one. Each gate can be used once.
A causal-switch quantum automaton reads one pair at a time and stores
the parity of the labels exactly on a single control qubit. How well
can a circuit with arbitrary quantum memory do when its choice of the
next gate is classical? If its best guaranteed success on one pair is
$p^*$, its optimal worst-case success on the parity of $m$ pairs is
$[1+(2p^*-1)^m]/2$. The result holds even when calls to different
pairs are interleaved adaptively. We prove a general version for
labelled blocks of finitely many channels without shared internal
memory, allowing all combinations of block inputs.

We then characterize the languages recognized with fixed memory.
General quantum updates give exactly the regular languages at a uniform
positive margin. With unitary updates and no further access to the
probe, the two letters must act by permutations of the minimal
automaton, and reading one then undoing zero must square to the identity.
These conditions suffice for zero error. For a family of word problems
on regular polygons with a prime number $p$ of vertices, the required
quantum dimension is $\Theta(\log p)$ at any fixed error tolerance
strictly between zero and one half, even with resets. For switches
with more than two gates we give a spectral criterion for exact
recognition of group word problems.
\end{abstract}
\raggedbottom
\setlength{\emergencystretch}{1.2em}
\setlength{\leftmargini}{2.35em}
\widowpenalty=6000
\clubpenalty=6000

\section{Reading a hidden bit}\label{sec:question}

Given a binary string $x_1\cdots x_m$, how much memory does it take to decide whether
the number of ones is even? A two-state machine starts with $s_0=0$ and updates
$s_j=s_{j-1}\oplus x_j$, where $\oplus$ is addition modulo two. It accepts if $s_m=0$.

Now hide each $x_j$ in two black boxes. The boxes implement unknown quantum gates
$U_j,V_j$ with the promise
\[
 U_j V_j=(-1)^{x_j} V_j U_j .
\]
Thus $x_j=0$ if the gates commute and $x_j=1$ if they anticommute. We know the set of
possible pairs and which two boxes form each pair. We may call each box once. We receive
neither its matrix nor the bit. Even for two pairs we have a new question. Can we tell
whether their labels agree without first identifying either label?

\paragraph*{Two ways to access the boxes.}
A \emph{causal-switch quantum automaton} (CSQA) reads one pair at a time. A quantum
switch sends a system through both gate orders in superposition. The sign in the promise
then becomes a relative sign between two components of a single control qubit. A minus
sign exchanges two distinguishable states of that qubit. Reusing the qubit implements
the two-state update above, with perfect accuracy at every length.

The competing circuit may keep arbitrarily large quantum memory. It chooses the next box
\emph{classically}, possibly using measurement outcomes. For instance, it can call $U_1$,
then $V_2$, then measure part of its memory to decide between $V_1$ and $U_2$. It makes
one final guess. Such circuits are called quantum circuits with classical control of
causal order (QC-CC). The word \emph{classical} describes the choice of the next call.
The circuit may retain quantum information between calls.

The query budget is essential. With a second use of $U$, an ordinary circuit
can reproduce the switch by calling $U,V,U$ in that order~\cite[Eq.~(4)]{bavaresco2025}.
On one branch route the first $U$ through the target and the second through a spare
register. Exchange these roles on the other branch. The gate $V$ acts on the target
in both branches. The spare undergoes $U$ either way, leaving no record of the
branch. We count a call as one use of a specified black box in the circuit model.

\paragraph*{How much can a joint test gain?}
First test two pairs independently, each with success probability $q$. The parity is
right if both answers are right or both are wrong. Its success probability is
\[
 q^2+(1-q)^2=\frac{1+(2q-1)^2}{2}.
\]
For example, $q=3/4$ gives $5/8$. Score a correct answer as $+1$ and an error as $-1$.
The mean score $2q-1$ is the \emph{success bias}. The parity score is the product of
the individual scores, so independence makes the biases multiply.

\paragraph*{Main results.}
For a single pair let $p^*$ denote the highest success probability a QC-CC
circuit can guarantee on \emph{every} allowed input. Our first result is that
independence is optimal. A joint circuit may choose its calls adaptively
without ever estimating an individual bit. Its best guaranteed parity success is
\begin{equation}\label{eq:intro-parity}
                 P^*_m=\frac{1+(2p^*-1)^m}{2}.
\end{equation}
Theorem~\ref{thm:xor} proves this in a more general setting. Each bit can be
specified by several quantum operations, and different positions may have
different promises. The key is to attach an upper bound to every partial list
of calls. Whenever a circuit makes another call, only one of the local bounds
needs updating.

Whenever $p^*<1$, the best worst-case success therefore tends to
one half as the stream grows. Section~\ref{sec:consequences} gives
a short proof that this happens on a concrete set of ten gates.
A switch still reads the parity exactly. The distinction concerns
access to the boxes, even when the competing circuit has unlimited
quantum memory.

\paragraph*{What can the machine remember?}
Once the labels are known, one classical bit suffices for parity. For other languages,
the way the machine updates its memory matters. A machine that can reset its control
after reading each label can simulate any deterministic finite automaton. With
reversible updates and no further access to the system sent through the gates, the
machine can count ones modulo two but cannot even test whether their number is
divisible by three. Section~\ref{sec:languages} explains this distinction by a condition
on the two letter actions of the minimal automaton.

For the memory comparison, \emph{both} machines have a switch and can
therefore learn each label perfectly. Consider words of rotations and reflections of a regular polygon
with a prime number $p$ of vertices. The task is to decide whether
the combined symmetry returns every vertex to its starting point.
The quantum machine uses $O(\log\log p)$
qubits and the classical machine needs $\Omega(\log p)$ bits at fixed
error between zero and one half. For the accuracy comparison, only the CSQA has a switch, while
the competing circuit can use as much quantum memory as it wishes.

\paragraph*{How to read the results.}
Section~\ref{sec:model} defines the machine and the competing circuits.
For an automata-first reading, take the ten-gate alphabet from
the opening paragraphs of Section~\ref{sub:strict}, then continue
with Section~\ref{sec:languages}. Theorem~\ref{thm:reversible}
characterizes the reversible case. Its condition can be checked
on the minimal deterministic automaton. Section~\ref{sec:memory}
distinguishes keeping a fixed error from merely obtaining some
positive margin for each polygon. Table~\ref{tab:contributions}
lists the contributions alongside their starting points.

\begin{table}[htbp]
\caption{Contributions and their starting points.}\label{tab:contributions}
\small
\setlength{\tabcolsep}{4pt}
\begin{tabularx}{\linewidth}{@{}p{.17\linewidth}>{\raggedright\arraybackslash}p{.33\linewidth}>{\raggedright\arraybackslash}X@{}}
\toprule
Result & Starting point & Contribution here \\
\midrule
Thm.~\ref{thm:xor} & Parallel parity and product rules & Exact bias for adaptive, interleaved calls and a worst-case guarantee \\
\addlinespace
Thms.~\ref{thm:regular}--\ref{thm:representation} & Compactness, reversible automata and orthogonality & The relative letter constraint, its converse and memory costs \\
\addlinespace
Thm.~\ref{thm:dihedral} & Cyclic fingerprints, Mercer's construction and unitary memory bounds & Switch implementation and extension of the logarithmic lower bound to channels with resets \\
\addlinespace
Thm.~\ref{thm:factorial} & Factorial phase construction & Necessary and sufficient spectrum for exact recognition \\
\bottomrule
\end{tabularx}
\end{table}

\paragraph*{Relation to earlier work.}
Chiribella~\cite{chiribella2012switch} gave the one-pair commutation test.
Procopio et al.~\cite{procopio2015} demonstrated it experimentally.
Araújo et al.~\cite{araujo2015witness} used a finite alphabet of ten
gates, later tested by Strömberg et al.~\cite{stromberg2023}.
Bavaresco, Murao and Quintino~\cite{bmq2021,bmq2022} compare
channel discrimination strategies by their allowed order of calls.
We use the history description of Wechs et al.~\cite{wechs2021}
to handle the choice of order at each step.

Rosgen and Watrous~\cite[Lemma~4.7 in the
preprint]{rosgen2005} give an exact parity identity when each input is an entire quantum channel
and the channels are used in parallel. Cleve et al.~\cite[Theorem~1.3 in the journal version]{cleve2008} prove that
biases multiply for parity in a two-player game. The separated players share a quantum state,
receive classical questions and are scored on the parity of their two answer bits. Here one
circuit receives quantum gates as its inputs.

Chiribella's product rule for estimating independent processes~\cite[Eq.~15 and
Theorem~2]{chiribella2012product} treats nonnegative product payoffs. A product of
correctness indicators rewards a circuit only when every guess is right.
For parity, two errors cancel. Theorem~\ref{thm:xor} treats a signed score and permits
several unfinished blocks. General product rules for semidefinite programs
\cite{mittal2007,lee2008} and discrimination norms for quantum strategies
\cite{gutoski2012,jencova2014} provide relevant tools. Our proof verifies
that multiplying bounds for separate experiments respects every adaptive
choice of the next slot.

Other query models study Boolean functions of one shared oracle
\cite{abbott2024,abbott2025}. Here each position supplies its own boxes.
For switches on more than two gates, previous work studies phases of
permuted products~\cite{araujo2014,taddei2021,renner2021} and the number
of calls needed in a definite order~\cite{renner2022}. Mordarski
\cite[Appendix~B]{mordarski2026} also describes the phases of permuted
products and the accumulation of commutation bits on a shared control.
Our question is which group
actions such phases allow when the same machine reads many blocks.

\section{How the machine reads a stream}\label{sec:model}

\subsection{States, registers and measurements}

A register has a finite-dimensional complex vector space with an inner product. A pure state
is a unit column vector $|v\rangle$. Its conjugate transpose is $\langle v|=|v\rangle^\dagger$.
The matrix $|v\rangle\langle v|$ projects onto its span. A qubit has basis vectors $|0\rangle$
and $|1\rangle$. Two registers of dimensions $a$ and $b$ have a joint space of dimension $ab$,
their tensor product. Its basis vectors are $|i\rangle\otimes|j\rangle$, abbreviated
$|i,j\rangle$ or $|ij\rangle$. A product operation $B\otimes C$ acts by
$(B\otimes C)|i,j\rangle=B|i\rangle\otimes C|j\rangle$. A joint pure state that cannot be
written as a product of two vectors is called entangled.

A gate is a unitary matrix $U$, so $U^\dagger U=UU^\dagger=I$, where $I$ is the identity.
A scalar of modulus one is called a \emph{phase}. Multiplying a whole state vector by
a phase leaves its physical state unchanged. A phase applied to only one component
of a superposition can be observed. We use the three Pauli gates
\[
 X=\begin{pmatrix}0&1\\1&0\end{pmatrix},\qquad
 Y=\begin{pmatrix}0&-i\\ i&0\end{pmatrix},\qquad
 Z=\begin{pmatrix}1&0\\0&-1\end{pmatrix}.
\]

A state that equals $|v_j\rangle$ with probability $p_j$ is described by the density matrix
$\rho=\sum_j p_j|v_j\rangle\langle v_j|$. Equivalently, a state is a positive semidefinite
matrix of trace one. We write $B\succeq 0$ if $B=B^\dagger$ and $\langle v|B|v\rangle\ge0$
for every vector, and $B\succeq C$ if $B-C\succeq0$. We use \emph{positive} in this
semidefinite sense, allowing zero eigenvalues. The trace $\mathrm{Tr}$ is the sum of
the diagonal entries. A yes/no measurement has an \emph{effect} $E$ with $0\preceq E\preceq I$.
The probability of YES is $\mathrm{Tr}(E\rho)$, and the NO effect is $I-E$. In particular, testing
for $|u\rangle$ on input $|v\rangle$ gives probability $|\langle u|v\rangle|^2$. A unitary acts
on density matrices by $\rho\mapsto U\rho U^\dagger$.

\subsection{One pair changes one qubit}

Call the system on which the gates act the \textbf{probe}, $P$. The \textbf{control}, $G$, is a
qubit. The quantum switch of Chiribella et al.~\cite{chiribella2013} with gates $U,V$ implements
\[
S(U,V)=|0\rangle\langle0|\otimes VU+|1\rangle\langle1|\otimes UV.
\]

Operators act on vectors from the rightmost factor first. In control branch $0$, the probe
encounters $U$ then $V$. In branch $1$, it encounters $V$ then $U$. Write $x=0$ for a commuting
pair and $x=1$ for an anticommuting pair, so $UV=(-1)^xVU$. Start the control in
$|+\rangle=(|0\rangle+|1\rangle)/\sqrt2$ and let $|\psi\rangle$ be any probe state. Direct
substitution gives
\[
S(U,V)(|+\rangle\otimes|\psi\rangle)
=\frac{|0\rangle+(-1)^x|1\rangle}{\sqrt2}\otimes VU|\psi\rangle.
\]

In either order alone, $VU|\psi\rangle$ and $-VU|\psi\rangle$ describe the same
state. In the switch, the sign multiplies only the coefficient of $|1\rangle$. The
common probe vector factors out and the two possible control states are orthogonal,
\[
 |+\rangle=\frac{|0\rangle+|1\rangle}{\sqrt2},\qquad
 |-\rangle=\frac{|0\rangle-|1\rangle}{\sqrt2}.
\]
The measurement with YES effect $|+\rangle\langle+|$ therefore identifies a commuting
pair with certainty and never answers YES on an anticommuting pair. Equivalently, one
may apply the Hadamard gate
$H_2=\tfrac1{\sqrt2}\left(\begin{smallmatrix}1&1\\1&-1\end{smallmatrix}\right)$
and measure in the $|0\rangle,|1\rangle$ basis. An unknown phase on either gate
multiplies both branches by the same phase and leaves the probabilities unchanged.

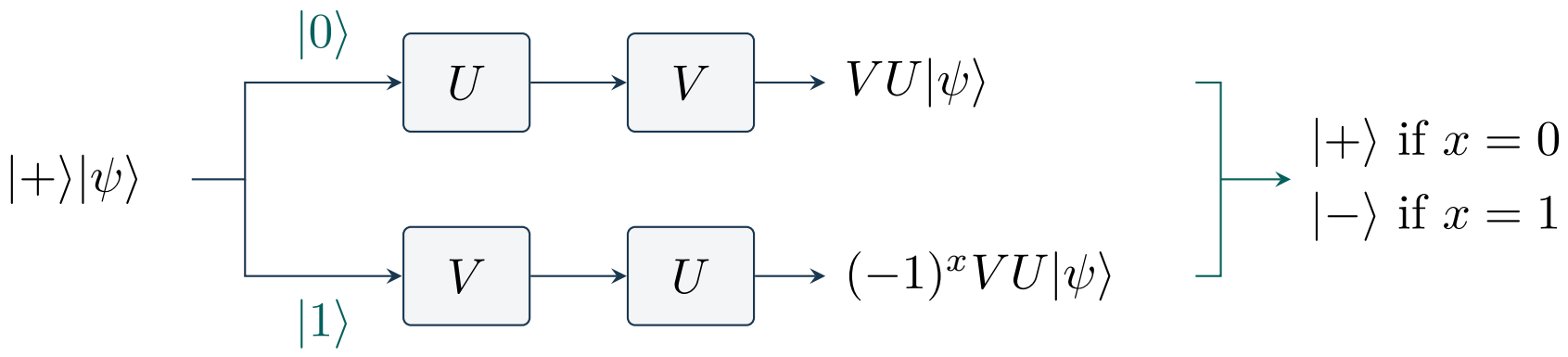
\begin{figure}[htbp]
\centering
\begin{tikzpicture}[x=1cm,y=1cm,>=stealth,font=\small,
 gate/.style={draw=csdeep,fill=csdeep!5,rounded corners=1.5pt,minimum width=9mm,minimum height=7mm},
 pathlabel/.style={text=csgreen,font=\small}]
\node at (0,0) {$|+\rangle|\psi\rangle$};
\draw[csdeep,->] (.84,0) -- (1.22,0) -- (1.22,.69) -- (2.34,.69);
\draw[csdeep,->] (1.22,0) -- (1.22,-.69) -- (2.34,-.69);
\node[pathlabel] at (1.78,1.03) {$|0\rangle$};
\node[pathlabel] at (1.78,-1.03) {$|1\rangle$};
\foreach \y/\first/\last in {.69/U/V,-.69/V/U}{
\node[gate] (a) at (2.8,\y) {$\first$};
\node[gate] (b) at (4.4,\y) {$\last$};
\draw[csdeep,->] (a.east)--(b.west);
\draw[csdeep,->] (b.east)--(5.36,\y);
}
\node[anchor=west] at (5.36,.69) {$VU|\psi\rangle$};
\node[anchor=west] at (5.36,-.69) {$(-1)^x VU|\psi\rangle$};
\draw[csgreen] (8,.69)--(8.18,.69)--(8.18,-.69)--(8,-.69);
\draw[csgreen,->] (8.18,0)--(8.68,0);
\node[anchor=west,align=left] at (8.68,0) {$|+\rangle$ if $x=0$\\[3pt]$|-\rangle$ if $x=1$};
\end{tikzpicture}
\caption{One switch on a plus control. The rows show coherent branches
of the same two calls. Factoring out the common probe vector leaves the
sign on the control. The control can pass directly to the next switch.}
\label{fig:switch}
\end{figure}

As Fig.~\ref{fig:switch} illustrates, the control alone records the bit.
To read parity, measure only at the end of the stream. A commuting pair preserves either control
state. An anticommuting pair exchanges $|+\rangle$ and $|-\rangle$. For example,
pairs $(X,Z),(I,X),(Z,X)$ have labels $1,0,1$. Starting from $|+\rangle$, the control visits
$|-\rangle,|-\rangle,|+\rangle$. The final plus outcome signals even parity.
Algebraically, with $Z=|0\rangle\langle0|-|1\rangle\langle1|$, the promised switch factors as
$Z^x\otimes VU$.

\subsection{Inputs, memory and readout}

\begin{definition}[Input pair and label]\label{def:pair}
An \textbf{oracle} is a black box that performs an unknown unitary gate on a
$d$-dimensional probe. A \textbf{block} is an ordered pair of such boxes. The promised
alphabet $\mathcal P=\mathcal C\sqcup\mathcal K$ consists of commuting blocks
(label $0$) and anticommuting blocks (label $1$), with both classes present.
The order in the pair names the boxes, leaving their call order to the circuit.
A word $w=b_1\cdots b_m$ contains $m$ blocks and uses $2m$ calls. Positions are
distinct even if two boxes implement the same gate. Write $\pi(b)$ for a block's
label and $\pi(w)=\pi(b_1)\cdots\pi(b_m)$ for the word of labels.
\end{definition}

The alphabet may be infinite. We begin the proof of the parity law on
finite sets, then extend the worst-case result to arbitrary promises. Anticommuting unitaries require even $d$, since
$\det(UV)=\det(-VU)=(-1)^d\det(UV)$ and the determinant is nonzero.
A \textbf{language} $L$ is a set of binary strings. On physical word $w$, the required answer
is YES exactly when $\pi(w)\in L$. This requirement covers \emph{every} choice of physical
representatives of the letters.

To describe a machine that ignores $P$, we use the \textbf{partial trace}
$\mathrm{Tr}_P$. On a product $B\otimes C$ with $C$ on $P$ it returns
$B\,\mathrm{Tr}(C)$, and the rule extends by linearity. Throughout, named registers
specify which factors an operator acts on, even if we regroup them for convenience.
The reduced state gives all probabilities for measurements on the remaining registers.
For example, tracing out the probe just after the switch on $|+\rangle\otimes|\psi\rangle$
leaves $|+\rangle\langle+|$ or $|-\rangle\langle-|$.

A \textbf{quantum channel}, also called a completely positive trace-preserving (CPTP) map, allows
unitary evolution, measurement with the result stored or discarded, and the preparation of a fresh
state. It has the form $\mathcal E(\rho)=\sum_j K_j\rho K_j^\dagger$ with $\sum_jK_j^\dagger K_j=I$.
These $K_j$ are its \emph{Kraus operators}. The sum condition preserves trace. The same formula
with $K_j\otimes I$ preserves positivity even on a larger register entangled with the input,
which is the meaning of complete positivity.

\begin{definition}[Causal-switch quantum automaton]\label{def:csqa}
Besides $G$ and $P$, a CSQA has a finite auxiliary register $Q$. The memory consists
of these three registers. It starts in a fixed state $\rho_0$. For each block the
machine performs the switch on $G,P$, then applies the same update once. At the end
it performs a fixed yes/no measurement, directly on $\rho_0$ for the empty word.
The register dimensions, update and measurement are independent of the word length.
Write $\mathcal W$ for the fixed quantum channel applied after the switch.
On the full space $G\otimes P\otimes Q$, put $S_b=S(U,V)\otimes I_Q$ for $b=(U,V)$. If the
word is $b_1\cdots b_m$, the state recurrence and acceptance probability are
\[
 \rho_j=\mathcal W(S_{b_j}\rho_{j-1}S_{b_j}^\dagger)\quad(1\le j\le m),
 \qquad P_{\rm acc}(b_1\cdots b_m)=\mathrm{Tr}(E\rho_m).
\]
Here $E$ is the fixed acceptance effect. Any measurement outcome used later must be
stored in the memory. In particular, the machine has no external record of earlier
blocks.
\end{definition}

Recognition with \textbf{margin} $\delta>0$ means acceptance at least $1/2+\delta$ on every YES
input and at most $1/2-\delta$ on every NO input, uniformly over all lengths. Equivalently, the
worst-case error is at most $1/2-\delta$. Zero error means $\delta=1/2$.

We distinguish the update rule from the registers that it can access.
\begin{itemize}
\item In a \textbf{reset-free} machine, the update has the form $\mathcal W(\rho)=W\rho W^\dagger$
for a unitary $W$, so it can be inverted.
\item A \textbf{probe-decoupled} machine applies its update and reads its answer only on $G,Q$. A
\textbf{full-space} machine may also act on and measure $P$. Probe decoupling still allows the update to
couple $G$ and $Q$ to each other.
\item A \textbf{classical-memory} machine can read each label exactly by preparing $G$ in
$|+\rangle$ and measuring it in the plus/minus basis after the switch. Between blocks it retains
only a classical state, updated by a fixed stochastic rule for that label. We count all its
joint classical states, including a retained control bit.
\end{itemize}

A probe-decoupled machine admits a useful description as an ordinary two-letter automaton.
On the reduced memory $G\otimes Q$, put $F=Z_G\otimes I_Q$. The factorization
$S(U,V)=Z_G^x\otimes VU$ gives the transition
\begin{equation}\label{eq:reduced}
 \rho\longmapsto \mathcal W_{GQ}(F^x\rho F^x).
\end{equation}
Here $\mathcal W_{GQ}$ is the update restricted to these two registers. For a unitary update the two
letter matrices are $W$ and $WF$. A unitary on the discarded probe leaves the partial trace
unchanged. Thus the rule also holds for an initially correlated probe. With full probe access
the product $VU$ can carry additional information about the physical pair.

The sign promise also has a converse. Suppose one wants a single fixed
measurement to recover a label for \emph{every} incoming probe state,
without ever accessing the outgoing probe. The two orders must then
differ by one fixed phase on one class and by its negative on the other.
Appendix~\ref{sec:unknown-probe} proves this claim and gives the corresponding
condition when the probe can be measured jointly with the control.

\begin{definition}[Classical control of causal order]\label{def:qccc}
For each length $m$ we allow a separate circuit and
arbitrary finite quantum memory. All $2m$ boxes, also called \emph{slots}, are
available from the start. The circuit calls each one once. A randomized fixed-order
circuit draws a permutation of the slots before the first call. Its outcome
probabilities are weighted averages of those for the individual orders, called a
\emph{convex mixture}. A QC-CC circuit may instead use measurement outcomes to
select the next unused slot. It can perform arbitrary quantum operations between calls.
For one block, the first choice fixes the order of both calls. For several blocks,
the circuit may interleave calls from different pairs. The CSQA always finishes
one pair before starting the next.
\end{definition}

\section{Parity under adaptive interleaving}\label{sec:parity}

In this section we give the competing circuit every box at the start.
Its task is to output the sum of the hidden labels modulo two, also called
their XOR. We first specify the class of inputs for which the result holds.

\begin{definition}[Labelled block of channels]\label{def:block}
A block has a finite nonempty set of named slots. Each slot $k$ has fixed
finite-dimensional input and output spaces $k_I,k_O$. A physical input
$c$ from a known nonempty finite set $\mathcal P$ specifies a channel for each slot
and has a label $\pi(c)\in\{0,1\}$. The boxes implement these channels
separately, without shared internal memory. A tester uses each slot exactly
once and reports one bit. We allow QC-CC testers as in Definition~\ref{def:qccc},
now with any finite positive number of slots per block. No two slots
share internal memory, even across blocks. The tester itself may
carry arbitrary finite quantum memory from one call to the next.
\end{definition}

The pairing of two unitaries is one example. Another is a block of three
channels labelled by whether at least two of them erase their input and
return a prescribed state. The promise can relate slots within a block.
Across blocks, every combination of physical inputs is allowed.
A strategy may call the first slot of one block, use its output when
calling a different block, then return to the first block.

\subsection{The optimal guarantee}

For a one-block tester $T$ let $s(T,c)$ be the probability of reporting
$\pi(c)$ correctly. A \emph{prior} $\mu$ is a probability distribution on
physical inputs. Two natural quantities are
\begin{equation}\label{eq:one-values}
 q(\mu)=\max_T\sum_{c\in\mathcal P}\mu(c)s(T,c),\qquad
 p^*=\max_T\min_{c\in\mathcal P}s(T,c).
\end{equation}
The first is the \textbf{Bayes value}, the best success on average for the given prior.
The second is the \textbf{minimax value}, the best success guaranteed on every input. A fair
coin gives $p^*\ge1/2$. For any prior $p^*\le q(\mu)$ because an average is at least the
smallest entry. A prior attaining $q(\mu)=p^*$ is called \emph{least favorable}.

The distinction matters even with two possible orders. For a known prior, a coin
toss between two strategies averages their scores and cannot beat the better one.
For a worst-case guarantee, randomization can help if the two strategies make
mistakes on different inputs.

\begin{theorem}[Exact parity law]\label{thm:xor}
Let $m\ge1$ labelled blocks have disjoint slots. Write $p_j^*$ for the
optimal worst-case success on block $j$. When all combinations of their
inputs are allowed, the optimal worst-case parity success is
\begin{equation}\label{eq:parity}
           P^*_m=\frac{1+\prod_{j=1}^m(2p_j^*-1)}{2}.
\end{equation}
For independent input draws with priors $\mu_j$, the optimal average
success is the same expression with $q_j(\mu_j)$ in place of $p_j^*$.
Independent optimal tests followed by XOR attain both optima, using
the appropriate one-block tests in each case.
\end{theorem}

Only the average statement asks for a distribution on the inputs. In
the worst-case statement an adversary can choose the whole word.
In particular, no balance between zero and one labels or symmetry between
slots is required.

\paragraph*{A two-slot example.}
A block contains two bits $a,b$ and has label $a\oplus b$. Box $A$
outputs $a$. Box $B$ outputs $b$ with probability $1/2$ and an
erasure symbol with probability $1/2$. These are channels with trivial
inputs and mutually orthogonal states for the possible symbols.
Reading both outputs and tossing a fair coin on erasure succeeds with
probability $3/4$ on every input. For the matching upper bound, choose
$a,b$ independently and uniformly. On erasure the outputs contain no
information about $b$, so the label remains a fair bit even given $a$.
Thus $p^*=3/4$. For two such blocks Theorem~\ref{thm:xor} gives the
$5/8$ of Section~\ref{sec:question}, even if a circuit looks for
erasures in both blocks before calling either $A$ box.

\paragraph*{Proof strategy.}
We begin with a fixed distribution of inputs.
Replace the search for the best circuit by a search for upper bounds
that are valid after every partial list of calls. If we can multiply
these bounds even when blocks are unfinished, no interleaving can
beat independent tests. Finally, a suitably chosen distribution will
turn this average bound into a guarantee against arbitrary words.

\subsection{From gate calls to matrices}

We want one matrix for the unknown gates and another for the tester, so their
matrix product has trace equal to an outcome probability. We call the map
$(B,C)\mapsto\mathrm{Tr}(BC)$ the \emph{trace pairing}. Call the slots of a pair $A$ and $B$. The four spaces $A_I,A_O,B_I,B_O$ are the respective
input and output of each gate. Represent a gate $U$ by the vector $|U\rangle\!\rangle=\sum_i |i\rangle\otimes U|i\rangle$ and the
positive matrix $C_U=|U\rangle\!\rangle\langle\!\langle U|$, its \textbf{Choi matrix}. For the
identity on a qubit the vector is $|00\rangle+|11\rangle$. Tracing out the output of $C_U$ gives
$I$ because the columns of $U$ are orthonormal. The vector is deliberately unnormalized so this
identity has no dimension factor.

For $c=(U,V)$ put $J_c=(C_U\otimes C_V)^{\mathsf T}$ with wires ordered $A_I,A_O,B_I,B_O$. The
superscript $\mathsf T$ means ordinary transpose in the chosen bases. For one slot the reason
for this convention can be checked directly. Prepare $\rho$, call $U$ and measure $E$. Expanding
the Choi vector gives
\[
 \mathrm{Tr}\big[(\rho\otimes E^{\mathsf T})C_U^{\mathsf T}\big]
 =\mathrm{Tr}(E U\rho U^\dagger).
\]
For two slots the analogous probability of outcome $x$ is $\mathrm{Tr}(T_xJ_c)$, where the
positive matrices $T_0,T_1$ describe the tester.
We will use this formula to turn matrix inequalities into bounds on success.

The key observation is that if $X\succeq Y$ and $T\succeq0$, then
$\mathrm{Tr}(TX)\ge\mathrm{Tr}(TY)$. In an eigenbasis of $T$, the difference
is a sum of products of nonnegative eigenvalues of $T$ and nonnegative
diagonal entries of $X-Y$.

Write $(a,b)$ for either order of the two slot names. The fixed-order tester theorem of
Chiribella, D'Ariano and Perinotti~\cite[Lemma~8, Eq.~(67) and Theorem~11]{chiribella2009}
states that $T_0,T_1\succeq0$ describe a physical tester in that order if and only if there are
positive matrices $\Xi$ on $a_I,a_O,b_I$ and $\xi$ on $a_I$ satisfying
\begin{equation}\label{eq:tester}
T_0+T_1=\Xi\otimes I_{b_O},\qquad \mathrm{Tr}_{b_I}\Xi=\xi\otimes I_{a_O},\qquad \mathrm{Tr}\xi=1.
\end{equation}

For order $A,B$, $\xi$ describes the input to $A$ and $\Xi$ additionally describes
the part of the circuit that processes $A$'s output and prepares the input to $B$.
For order $B,A$ the roles are reversed.
For example, consider the total probability of the two outcomes. We use
$\mathrm{Tr}[(R\otimes I)S]=\mathrm{Tr}[R\,\mathrm{Tr}_{\rm last}(S)]$, which
follows by checking a product matrix $S$ and extending by linearity. In order
$A,B$, tracing out the later gate first gives
\[
\begin{aligned}
 \mathrm{Tr}[(T_0+T_1)J_c]
 &=\mathrm{Tr}[\Xi(C_U^{\mathsf T}\otimes I_{B_I})]\\
 &=\mathrm{Tr}[(\xi\otimes I_{A_O})C_U^{\mathsf T}]
 =\mathrm{Tr}\xi=1 .
\end{aligned}
\]
The first and last steps use the fact that tracing a gate's output leaves the
identity on its input. The middle step uses the second equality in~\eqref{eq:tester}.

For a general channel $\mathcal E$ with Kraus operators $K_i$, set
$C_{\mathcal E}=\sum_i |K_i\rangle\!\rangle\langle\!\langle K_i|$,
using the same vector formula for rectangular matrices. The trace over
the output again gives the identity since $\sum_i K_i^\dagger K_i=I$.
In a block take $J_c$ to be the tensor product of the transposed Choi
matrices of its slots. All the probability formulas extend by linearity.
For a word $w=(c_1,\ldots,c_m)$ of physical inputs set
$J_w=J_{c_1}\otimes\cdots\otimes J_{c_m}$. This tensor product specifies
which channel occupies each slot. It imposes no order on the calls.
Throughout, equally named wires are matched by permuting tensor factors.

\subsection{Following a choice of calls}

If there are $N$ slots in total, a \textbf{history} is a list of the distinct slots called so far, in the order they were called.
Write $\tau=(k_1,\ldots,k_j)$ for a prefix of length $j$ and $\eta$ for a complete history of
all $N$ slots. A QC-CC circuit may choose its next slot from previous measurement outcomes.
Several sequences of outcomes can lead to the same history. Their contributions add because the
choice of order is classical.
For an answer $y$ and a complete history $\eta$, the matrix $T_{y,\eta}$ records
the \emph{joint} probability
\[
 \Pr_T(y,\eta\mid w)=\mathrm{Tr}(T_{y,\eta}J_w).
\]
It includes the probability of reaching $\eta$, which can itself depend on $w$.
Conditioning on $\eta$ would lose that weight. Summing over $\eta$ gives the outcome
effect $T_y$ for the whole circuit.

\begin{definition}[Tester matrices]\label{def:histories}
A tester has positive pieces with $T_y=\sum_\eta T_{y,\eta}$. It has positive
matrices $H_\tau$ for nonempty histories, acting on the earlier input-output pairs and the input
of the last slot. For a history $\tau$, let $\tau k$ denote its extension by an unused slot
$k$. With $r$ denoting the last slot of the history on the right, the normalization identities are
\begin{equation}\label{eq:histories}
\begin{aligned}
T_{0,\eta}+T_{1,\eta}&=H_\eta\otimes I_{r_O} &&\text{(complete history)},\\
\sum_{k\notin\tau}\mathrm{Tr}_{k_I}H_{\tau k}&=H_\tau\otimes I_{r_O} &&\text{(nonempty, incomplete history)},\\
\sum_k\mathrm{Tr}_{k_I}H_k&=1 &&\text{(initial choice)} .
\end{aligned}
\end{equation}
\end{definition}

The middle equality sums over
\textbf{all possible next calls}. It is the matrix form of summing branch probabilities to recover
their parent's probability.
These equalities characterize the allowed circuits in both directions.
Take one-dimensional external input and output in Wechs et al.~\cite{wechs2021}
and retain the bit $y$ as the classical outcome. Proposition~13 decomposes each
outcome matrix into positive matrices for complete histories, denoted here by
$T_{y,\eta}$. Summing these over $y$ for a fixed history gives the terminal
matrix in Proposition~5. Its Eq.~(31) gives the three displayed identities with
the prefix matrices denoted here by $H_\tau$. The trace over the external
output is trivial because that output is one-dimensional.
Conversely, Proposition~13 realizes every such family as a physical
QC-CC circuit. Thus optimizing over these matrices includes precisely
the strategies allowed here, with arbitrary finite quantum memory.

To compare this description with a fixed-order tester, take just one pair and
suppose $A$ is always first. There is only one possible history at either depth.
Putting $H_A=\xi$ and $H_{AB}=\Xi$ in~\eqref{eq:histories} recovers~\eqref{eq:tester}.
With several possible next calls, the middle equality holds only after their
contributions have been added. This sum is where adaptivity enters the proof.

\subsection{An upper bound for every history}

For a Hermitian matrix $X$ on the slot wires, define the optimal signed score
\[
  \beta(X)=\max_T\tr[(T_0-T_1)X].
\]
Exchanging the outcomes shows $\beta(X)\ge0$. This quantity is a
success bias when we take the difference between the two weighted classes,
\[
 \Omega_x=\sum_{\pi(c)=x}\mu(c)J_c,\qquad
 \Delta=\Omega_0-\Omega_1,\qquad M=\Omega_0+\Omega_1 .
\]
Indeed each physical input contributes its probability times the
difference between correct and incorrect answer probabilities. Thus
$\beta(\Delta)=2q(\mu)-1$. For $M$, always answering zero attains
$\beta(M)=1$, since the two outcome probabilities sum to one.

The maximization has a linear objective, linear equalities and positive
matrix variables. Such an optimization is a \emph{semidefinite program}.
Its dual assigns a matrix to each history, including a scalar at the
empty history. The scalar certifies an upper bound on the score.

\begin{lemma}[History certificates]\label{lem:certificate}
The value $\beta(X)$ is the least real number $b$ for which Hermitian
matrices $Y_\tau$ exist on all input and output wires in $\tau$, with
$Y_\emptyset=b$ and
\begin{equation}\label{eq:dual}
\begin{aligned}
 Y_\eta&\succeq X,\qquad Y_\eta\succeq-X
    &&\text{for every complete history }\eta,\\
 \tr_{k_O}Y_{\tau k}&=Y_\tau\otimes I_{k_I}
    &&\text{for every unused slot }k .
\end{aligned}
\end{equation}
The second equality includes $\tau=\emptyset$. At the first call
it reads $\tr_{k_O}Y_{(k)}=bI_{k_I}$ for every possible choice of $k$.
\end{lemma}
\begin{proof}
We derive the bound first. Take the objective
$\sum_{\eta,y}(-1)^y\tr(T_{y,\eta}X)$.
For each equality of~\eqref{eq:histories}, subtract the left side from
the right. Multiply the differences by $Y_\eta,Y_\tau,b$, respectively,
take traces of the matrix products, and add them to the objective.
On a tester all additions are zero. Regrouping gives
\[
\begin{aligned}
 b&+\sum_{\eta,y}\tr\!\left[T_{y,\eta}\big((-1)^yX-Y_\eta\big)\right]\\
  &+\sum_{\tau,k\notin\tau}
       \tr\!\left[H_{\tau k}
       \big(\tr_{k_O}Y_{\tau k}-Y_\tau\otimes I_{k_I}\big)\right].
\end{aligned}
\]
The second sum includes the empty prefix. For instance, each
$H_{\tau k}$ occurs in two constraints. Pairing $H_{\tau k}\otimes I_{k_O}$
with $Y_{\tau k}$ gives the partial trace in its coefficient.
Pairing $\tr_{k_I}H_{\tau k}$ with the parent gives the identity factor. With~\eqref{eq:dual} the first
sum is nonpositive and the second vanishes. This proves the upper bound.

To see why the best bound is sharp, temporarily regard the $H$ matrices
as free Hermitian variables. Their positivity already follows by backward
induction in~\eqref{eq:histories}, starting with the positive terminal
pieces. For the last display to have a finite supremum when the equalities
are removed, every coefficient of a free matrix must vanish, and every
coefficient of a positive piece must be negative semidefinite. Otherwise
scaling a suitable matrix makes the expression arbitrarily large.
These are exactly the dual constraints~\eqref{eq:dual}.

The feasible set is compact. It is closed, and taking traces from the root
bounds every child trace by its parent's trace times the dimension of
the parent's last output. The terminal pieces are bounded in the same way.
There is also a strictly feasible tester. Set $d_k=\dim k_I$ and take
\[
 H_\tau=\frac{(N-|\tau|)!}{N!\prod_{i\in\tau}d_i}\,I,\qquad
 T_{y,\eta}=\frac{1}{2N!\prod_i d_i}\,I .
\]
Tracing the next input cancels $d_k$ and there are $N-|\tau|$ possible
children. The other equalities follow directly. All terminal pieces are
positive definite. Slater's theorem~\cite[Section~5.2.3]{boyd2004} therefore
gives equality of the optimal values and attainment in the dual.
\end{proof}

\subsection{Multiplying the bounds}

\begin{figure}[htbp]
\centering
\begin{tikzpicture}[x=1cm,y=1cm,>=stealth,font=\small,
 hist/.style={draw=csdeep,rounded corners=2pt,align=center,inner sep=5pt,fill=csdeep!3},
 line/.style={->,draw=csdeep,thick},call/.style={fill=white,inner sep=2pt,font=\footnotesize}]
\node[hist] (start) at (0,0) {No calls\\[2pt]$\beta_1\beta_2$};
\node[hist] (one) at (0,-1.7)
   {$A_1$\\[2pt]$\textcolor{csgreen}{Y^{(1)}_{A_1}}\ \beta_2$};
\node[hist] (both) at (0,-3.5)
   {$A_1,B_2$\\[2pt]$Y^{(1)}_{A_1}\otimes\textcolor{csgreen}{Y^{(2)}_{B_2}}$};
\node[hist] (a) at (-3,-5.4)
   {$A_1,B_2,B_1$\\[2pt]$\textcolor{csgreen}{Y^{(1)}_{A_1 B_1}}\otimes Y^{(2)}_{B_2}$};
\node[hist] (b) at (3,-5.4)
   {$A_1,B_2,A_2$\\[2pt]$Y^{(1)}_{A_1}\otimes\textcolor{csgreen}{Y^{(2)}_{B_2 A_2}}$};
\draw[line] (start)--(one);
\draw[line] (one)--(both);
\draw[line] (both)-- node[call,above left]{finish pair 1} (a);
\draw[line] (both)-- node[call,above right]{finish pair 2} (b);
\draw[dashed,csdeep] (start.east)--++(1.05,0) node[right,font=\footnotesize]{three other first calls};
\draw[dashed,csdeep] (one.east)--++(1.05,0) node[right,font=\footnotesize]{two other next calls};
\end{tikzpicture}
\caption{Part of the history tree for two pairs, with $\beta_j=\beta(X_j)$.
After $A_1,B_2$ both pairs are open. Either next choice changes just one
factor, shown in green. Tracing its last output recovers the parent
matrix tensored with the identity on the new input.}
\label{fig:history}
\end{figure}
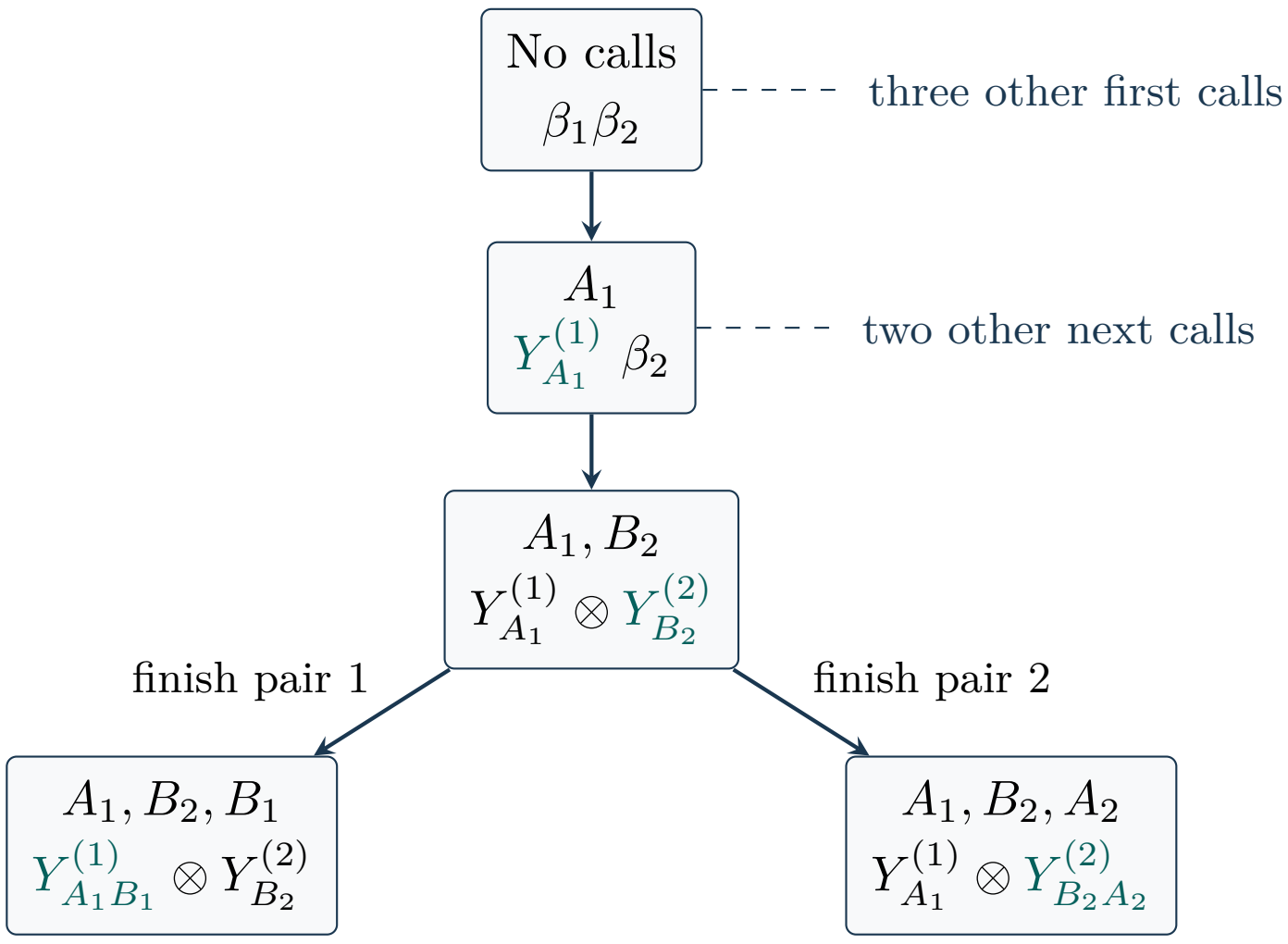

\begin{lemma}[Product identity]\label{lem:product-bias}
For Hermitian matrices $X_1,\ldots,X_m$ on disjoint blocks of slots,
\[
 \beta(X_1\otimes\cdots\otimes X_m)=\prod_{j=1}^m\beta(X_j).
\]
On the left the tester may interleave all calls adaptively.
\end{lemma}
\begin{proof}
Run the optimal local testers separately and XOR their answers. Expanding
the even and odd sums gives the difference of the two resulting effects as
$\bigotimes_j(T^{(j)}_0-T^{(j)}_1)$. The trace pairing factors, proving
the lower bound.

For the upper bound, choose optimal certificates $Y^{(j)}$ from
Lemma~\ref{lem:certificate}, with $Y^{(j)}_\emptyset=\beta(X_j)$.
From a global history $\tau$, erase all calls outside block $j$ to
obtain its local history $\tau|_j$. Set
\begin{equation}\label{eq:product-bound}
                 Z_\tau=\bigotimes_jY^{(j)}_{\tau|_j}.
\end{equation}
Even if a block is left unfinished for many steps, its factor stays
unchanged until it is used again (Fig.~\ref{fig:history}). Appending
slot $k$ changes only the factor of its own block. The trace rule there
implies $\tr_{k_O}Z_{\tau k}=Z_\tau\otimes I_{k_I}$ globally.

At a complete history we must check both signs. If $A\succeq\pm B$ and
$C\succeq\pm D$, where each expression denotes two inequalities, then
\[
 A\otimes C\pm B\otimes D
 =\tfrac12\big[(A+B)\otimes(C\pm D)+(A-B)\otimes(C\mp D)\big]\succeq0 .
\]
Both products on the right are positive since their factors are positive.
Induction gives $Z_\eta\succeq\pm\bigotimes_j X_j$ at every leaf $\eta$.
This is a feasible certificate for the joint problem. Its root value is
$\prod_j\beta(X_j)$, proving the upper bound.
\end{proof}

\subsection{From averages to arbitrary words}

\begin{proof}[Proof of Theorem~\ref{thm:xor}]
For two blocks, subtract the prior-weighted matrix of odd inputs from
that of even inputs. Independence gives
\[
\begin{aligned}
 &\Omega^{(1)}_0\otimes\Omega^{(2)}_0+
  \Omega^{(1)}_1\otimes\Omega^{(2)}_1
 -\Omega^{(1)}_0\otimes\Omega^{(2)}_1-
  \Omega^{(1)}_1\otimes\Omega^{(2)}_0\\
 &=\Delta_1\otimes\Delta_2 .
\end{aligned}
\]
For $m$ blocks the expansion of $\bigotimes_j\Delta_j$ assigns a minus
sign exactly to the odd strings. Lemma~\ref{lem:product-bias} gives
the optimal average bias $\prod_j(2q_j(\mu_j)-1)$.

For the worst case, first find a least-favorable prior in each block.
For a single block let $S$ contain all vectors of tester success probabilities,
one coordinate per physical input. The set is convex by randomization and
compact as the continuous image of the feasible set in the proof of
Lemma~\ref{lem:certificate}.

By the definition of $p^*$, $S$ is disjoint from the open convex set of vectors
whose coordinates all exceed $p^*$. The separating hyperplane theorem for
disjoint convex sets, one open~\cite[Section~2.5.1]{boyd2004}, gives a nonzero
vector $u$ with
\[
 \max_{s\in S}u\cdot s\ \le\ \inf_{z:\ z_c>p^*\ \mathrm{for\ all}\ c}u\cdot z .
\]
If any $u_c$ were negative, sending $z_c$ to $+\infty$ would give an infimum of
$-\infty$. Thus $u\ge0$. Scale $u$ to sum to one. The infimum becomes $p^*$,
so $q(u)\le p^*$. By~\eqref{eq:one-values} the reverse inequality holds as well.

Take the product of these least-favorable priors. Every joint tester's
worst-case success is bounded above by its average on that product
distribution. The average formula now gives the right side of~\eqref{eq:parity}.

Conversely, fix any input word. Run independent optimal worst-case testers
on its blocks. Each local score has mean at least $2p_j^*-1\ge0$. The
parity score is their product, including when two mistakes cancel. The
scores are independent on this fixed word, so the expected product is at
least $\prod_j(2p_j^*-1)$. This proves attainment.
\end{proof}

\begin{corollary}[Arbitrary input promises]\label{cor:infinite}
For worst-case success Theorem~\ref{thm:xor} also holds when the
physical inputs to each block form an arbitrary nonempty set. The
number of slots and their dimensions stay fixed. Replace each
minimum over inputs by an infimum.
\end{corollary}
\begin{proof}
For one block, the set of testers attaining success at least $t$
on every input is closed. Indeed, it is the intersection of the
closed sets defined by the individual inputs. Compactness of the
tester set therefore gives an optimal tester, by taking a convergent
subsequence of testers approaching the supremum. Independent optimal
testers give the lower bound as in the finite case.

For an upper bound fix $\varepsilon>0$. For every tester on block $j$
there is an input on which it succeeds with probability less than
$p_j^*+\varepsilon$. For each input, the set of testers it exposes
in this way is open in the tester set by continuity. Finitely many
such sets still cover the compact tester set. Restrict block $j$ to
the corresponding finite list of inputs. Its new optimum lies between
$p_j^*$ and $p_j^*+\varepsilon$. Restricting every block can only
increase the joint optimum. Apply the finite theorem and let
$\varepsilon$ decrease to zero.
\end{proof}

This extension uses no prior on an infinite input set. In particular
it does not require that a worst input exist for every tester.

A related question starts with a network specified by the probabilities it assigns
to local operations. Which such networks can be realized by a circuit that chooses
its next call classically? For two recent characterizations see Wei and
Pang~\cite{wei2026} and Wechs, Abbott and Branciard~\cite{wechs2026}.

\section{Consequences for streams of hidden bits}\label{sec:consequences}

\subsection{An alphabet where the advantage is strict}\label{sub:strict}

One must still show that some alphabet has $p^*<1$. As Araújo et
al.~\cite[footnote~8 of the preprint]{araujo2015witness} observe, on
$I,X,Y,Z$ each gate can be identified perfectly. Apply it to half of
$(|00\rangle+|11\rangle)/\sqrt2$. The four possible output vectors
are orthogonal since the inner product for gates $U,V$ is
$\tr(U^\dagger V)/2$. Even a prescribed order thus suffices.

Write $\sigma_0=I,\sigma_1=X,\sigma_2=Y,\sigma_3=Z$. For a real
three-dimensional vector $n$ put $\sigma_n=\sum_{a=1}^3 n_a\sigma_a$.
Direct multiplication gives
\[
  \sigma_n\sigma_m=(n\cdot m)I+i\sigma_{n\times m}.
\]
Thus unit axes define gates and perpendicular axes anticommute.
Add $(\sigma_a\pm\sigma_b)/\sqrt2$ for $1\le a<b\le3$ to the four
original gates. Write $\Tpair$ for all 52 ordered promised pairs
on these ten gates and $\Qpair$ for all
promised pairs of qubit unitaries.

The one-pair bound $p^*<1$ is known for both alphabets.
Chiribella~\cite[Eqs.~(7)--(8) and the ensuing proof]{chiribella2012switch}
exhibited two channels that no fixed-order circuit can distinguish
perfectly with one call per gate. As Araújo et al.~\cite[Eq.~(82) and
footnote~9 of the preprint]{araujo2015witness} explain, these channels
are averages over commuting and anticommuting qubit pairs, respectively.
By linearity, a perfect test on $\Qpair$ would distinguish the two
averages as well.

For the same ten gates used here, Araújo et al.~\cite[Eqs.~(85)--(87) of the preprint]{araujo2015witness}
computed a numerical upper bound of about $0.8690$ on the weighted
average success. The minimum over inputs cannot exceed that average.
We give a short direct proof of $p^*<1$ so that the parity separation
does not depend on a numerical calculation.

\begin{proposition}\label{prop:strict}
On $\Tpair$, and hence on $\Qpair$, the optimal worst-case one-pair success
with classical control of order is strictly less than one.
\end{proposition}
\begin{proof}
A perfect mixture would be perfect in each order of positive
weight. By exchanging the gate names we need only rule out order
$A,B$. In a single slot use the four orthonormal vectors
\[
  |a\rangle=\frac{1}{\sqrt2}\sum_{j=0}^1 |j\rangle\otimes
                      \overline{\sigma_a}|j\rangle .
\]
They are the normalized conjugate Choi vectors from the convention
of Section~\ref{sec:parity}. For an ordered pair write
$|ab\rangle=|a\rangle\otimes|b\rangle$. Put $N=T_0+T_1$.
Normalization gives $\langle ab|N|ab\rangle=1/4$, since its input
matrix is $4|ab\rangle\langle ab|$. In a perfect test, two vectors
with opposite labels must have zero matrix element between them
under $N$. Indeed each positive effect kills the vector on which
its answer would be wrong.

Take three distinct indices $a,b,c$ from $\{1,2,3\}$. The pair
$|ab\rangle$ anticommutes. Two copies of the gate
$(\sigma_a+\sigma_b)/\sqrt2$ commute. Their vector is
$(|aa\rangle+|ab\rangle+|ba\rangle+|bb\rangle)/2$.
The $aa$ and $bb$ terms already have zero matrix element with
$ab$. Thus $\langle ab|N|ba\rangle=-1/4$.

But $N=\Xi\otimes I_{B_O}$ by~\eqref{eq:tester}. On the second
slot $\tr_O(|a\rangle\langle b|)=\sigma_a\sigma_b/2
=\pm i\sigma_c/2$, while $\tr_O(|c\rangle\langle0|)=\sigma_c/2$.
It follows by tracing the last output that
\[
 \langle ab|N|ba\rangle=\pm i\langle a0|N|bc\rangle=0 .
\]
The last equality uses the opposite labels of $a0$ and $bc$.
This contradiction rules out perfection. The optimum is attained
by compactness, so there is a strictly positive gap.
\end{proof}

\paragraph*{An explicit error bound.}
The same calculation gives a conservative bound on the gap.
First fix the order $A,B$ and let $\epsilon$ be the maximum error on
$\Tpair$. For the normalized pair vectors in the proof write
$[u,v]=4\langle u|N|v\rangle$, so $[u,u]=1$. If $u$ and $v$ have
opposite labels, then
\[
 |[u,v]|\le
 \sum_{x=0}^1\sqrt{4\langle u|T_x|u\rangle}
               \sqrt{4\langle v|T_x|v\rangle}
 \le 2\sqrt{\epsilon}.
\]
The first inequality is Cauchy--Schwarz for the positive matrices
$T_x$. In each product one probability is an error and the other
is at most one.

Let $w=(|aa\rangle+|ab\rangle+|ba\rangle+|bb\rangle)/2$ be the
commuting input used above. The partial trace identity still gives
$|[ab,ba]|=|[a0,bc]|$. Expanding $2[ab,w]$ now yields
\[
 1\le 2|[ab,w]|+|[ab,aa]|+|[ab,bb]|+|[a0,bc]|
       \le 10\sqrt{\epsilon}.
\]
Thus some input has error at least $1/100$. The reverse order has
the same bound by exchange of the gates. In any classical mixture,
group the circuits by their first call. One order has probability
at least $1/2$. The conditional tester for that order has an input
with error at least $1/100$, so the mixture errs on that input with
probability at least $1/200$. Hence $p^*\le199/200$ on $\Tpair$ and
on its superset $\Qpair$.

\subsection{One extra call at specified positions}

Suppose a specified set of $e$ positions among $m$ pairs each receives
a third box implementing a second copy of its $U$ gate. This is a new
input promise with three slots at those positions. Their one-block bias
is one by the controlled routing construction in Section~\ref{sec:question}.
For the remaining pairs let $p^*$ be the common one-pair optimum.
Theorem~\ref{thm:xor} therefore gives the exact guarantee
\[
             \frac{1+(2p^*-1)^{m-e}}2 ,
\]
where the empty product equals one. For an infinite alphabet use
Corollary~\ref{cor:infinite}. In particular
$3m$ calls suffice for perfect parity in a fixed order. Here the locations
of the extra boxes are given before any calls are made.

\subsection{Noise on the control}

We now compare the simplest switch protocol with the best noiseless QC-CC
circuit. A phase flip applies $Z_G$, which exchanges the plus and minus states.
Random phase flips reduce the off-diagonal entries of the control state, where
the relative sign is stored. This effect is called dephasing.

\begin{corollary}[Independent control flips]\label{cor:dephasing}

Consider any promised pair alphabet with the sign promise, and let $p^*$ be its one-pair optimum. Prepare $G$ in $|+\rangle$, take $W=I$, and read parity by the final plus/minus measurement.
Suppose the only noise is a flip $Z_G$ independently after each switch with probability
$\lambda\in[0,1/2]$. Averaging over the flip gives the dephasing channel
$\rho\mapsto(1-\lambda)\rho+\lambda Z_G\rho Z_G$ on the control. It multiplies the
off-diagonal entries by $1-2\lambda$. At every length $m\ge1$ this protocol has success
\[
\frac{1+(1-2\lambda)^m}{2}.
\]

Its worst-case success strictly exceeds that of optimal noiseless QC-CC at every positive length
exactly when $\lambda<1-p^*$.
\end{corollary}
\begin{proof}
Each flip toggles the accumulated answer. The final readout is correct exactly when an even
number of flips occurred. Each flip contributes a random sign
of mean $1-2\lambda$, so the mean product is $(1-2\lambda)^m$. By Theorem~\ref{thm:xor} and Corollary~\ref{cor:infinite} the
competitor's bias is $(2p^*-1)^m$. Both bases are nonnegative. The switch bias exceeds the circuit bias
precisely when $\lambda<1-p^*$, with equality at the threshold.
\end{proof}

\textbf{Finite lengths and uniform recognition.}
A strict advantage at every finite length need not give a uniform positive margin.
For any fixed $0<\lambda\le1/2$ the margin of this protocol is
$(1-2\lambda)^m/2$, which tends to zero as $m$ grows. The threshold compares this
specific protocol with QC-CC. It places no upper bound on what other noisy CSQAs
might achieve.

\paragraph*{A guaranteed noise range.}
On either $\Tpair$ or $\Qpair$, Section~\ref{sub:strict} gives
$2p^*-1\le99/100$. Thus even without knowing the exact one-pair
optimum we obtain
\[
    P_m^*\le\frac{1+(99/100)^m}{2}.
\]
For example, at $m=500$ the right-hand side is below $0.504$.
Corollary~\ref{cor:dephasing} guarantees a strict advantage at every
positive length whenever $\lambda<1/200$. This sufficient condition
is conservative. The exact threshold remains $1-p^*$.

\subsection{Correlations with other Boolean functions}

For a set $S\subseteq\{1,\ldots,m\}$ let
$\chi_S(x)=(-1)^{\sum_{j\in S}x_j}$ be the sign of the parity on those positions. For a real
function $g$ on label strings, its Fourier coefficient is
$\widehat g(S)=2^{-m}\sum_x g(x)\chi_S(x)$. This is its mean correlation with that parity
under uniform labels.

\begin{corollary}[Balanced labels]\label{cor:fourier}
Draw the $m$ physical pairs independently from a prior $\mu$ with both label probabilities
$1/2$, and write $\beta=2q(\mu)-1$. For any QC-CC tester let $g(x)$ be the conditional mean of
$(-1)^y$, where $y$ is its output bit, given label string $x$. Then
$|\widehat g(S)|\le\beta^{|S|}$ for every $S$, with the empty power equal to one. For a function
$f:\{0,1\}^m\to\{-1,+1\}$ whose nonzero Fourier coefficients have $|S|\ge k$,
\[
 |\mathbb E[f(x)g(x)]|\le \beta^k\sum_S|\widehat f(S)|.
\]
\end{corollary}
\begin{proof}
Independence and label balance make $x$ uniform. In the average of $(-1)^y\chi_S(x)$,
each pair in $S$ contributes $\Delta$, and each outside $S$ contributes $M$.
Since $\beta(M)=1$, Lemma~\ref{lem:product-bias} gives the bound
$\beta^{|S|}$. Flipping the tester's final bit
negates the correlation, yielding the bound in absolute value. Finally the $2^m$ functions
$\chi_S$ are an orthonormal basis under the uniform average. Indeed, the product of two
different ones has a bit occurring just once, whose two values cancel. Thus
$f=\sum_S\widehat f(S)\chi_S$ and the triangle inequality gives the displayed estimate.
\end{proof}

\section{Languages recognized with fixed memory}\label{sec:languages}
\subsection{What resets permit}
Consider two languages. In the first, the machine accepts once it has seen at least one $1$. A
classical automaton needs only two states, ``none so far'' and ``seen one.'' On a $1$, both states
go to ``seen one.'' That update erases the previous distinction. In the second language the machine
accepts an even number of $1$s. A $1$ exchanges the two states ``even'' and ``odd,'' an invertible
update. We ask how the ability to erase a distinction changes recognition.

A deterministic finite automaton (DFA) has a finite set of states, an initial state, a rule
$t(q,x)$ for each state and letter, and a set of accepting states. Languages recognized by such a
machine are called \textbf{regular}.

We will need a distance that measures how well two memory states can be told apart. For states
$\rho,\sigma$ the \emph{trace distance} is
\begin{equation}\label{eq:trace-distance}
 d_{\rm tr}(\rho,\sigma)
 =\max_{0\preceq E\preceq I}|\mathrm{Tr}[E(\rho-\sigma)]|
 =\tfrac12\sum_j|\lambda_j|,
\end{equation}
where $\lambda_j$ are the eigenvalues of $\rho-\sigma$. To see the second equality, diagonalize
the difference. Each diagonal entry of $E$ in this basis lies in $[0,1]$. Projecting onto the
positive eigenspace attains the sum of the positive eigenvalues, and the negative eigenvalues
have the same total absolute value because $\mathrm{Tr}(\rho-\sigma)=0$.

\begin{theorem}[Machines with resets recognize exactly the regular languages]\label{thm:regular}
A language recognized by a CSQA with general quantum updates and positive margin is regular.
Conversely, every regular language has a probe-decoupled CSQA with zero error.
\end{theorem}
\begin{proof}
\textbf{Simulating a DFA.} Store its current state $q$ in an orthonormal basis of $Q$ and prepare $G$ in
$|+\rangle$. After the switch, measure $G$ to learn the current letter $x$, update $q$ to $t(q,x)$,
and prepare $G$ in $|+\rangle$ for the next pair. This is a fixed channel. With
$|s_0\rangle=|+\rangle$ and $|s_1\rangle=|-\rangle$, its Kraus operators are
\[
K_{x,q}=|+\rangle\langle s_x|\otimes|t(q,x)\rangle\langle q|.
\]

Their adjoint products sum to the identity even when several old states have the same successor.
Start $Q$ in the initial DFA state and project at the end onto the span of its accepting
states. After each prefix the register holds precisely the DFA state reached by that prefix.

\textbf{Constructing a DFA from a CSQA.} Choose one physical representative of each
label. The same machine must still recognize every binary word using just these
two blocks. There is now one channel per letter. Call two prefixes equivalent if
every common suffix gives the same membership answer. Otherwise a suffix
\emph{distinguishes} them. Applying that suffix and then measuring defines a
binary test on the two prefix states. Indeed, if the suffix channel has Kraus operators $K_j$,
the test has effect $\sum_jK_j^\dagger E K_j$, which lies between zero and $I$. If the machine
has margin $\delta$, the probabilities differ by at least $2\delta$. Equation~\eqref{eq:trace-distance}
then gives the same lower bound on the trace distance between the prefix states.

The set of density matrices in a fixed finite dimension is closed and bounded, hence
compact. It can be covered by finitely many balls of radius less than $\delta$.
Each ball contains prefix states from at most one equivalence class, by the
$2\delta$ separation. The finitely many classes form the states of a DFA, with the
class of the empty word as its initial state. Appending a letter gives a well-defined
transition because equivalent prefixes agree on every continuation beginning with that letter.
Acceptance is determined by the empty continuation. This is the finite-dimensional regularity
argument for general quantum automata \cite{li2012}.
\end{proof}

\subsection{Which reversible letter updates fit a switch?}

The proof of Theorem~\ref{thm:regular} identified prefixes that lead to the same DFA \emph{state}. We now
compare the \emph{functions} that two words induce on all states. Take the prefix
classes from that proof as the minimal DFA. It is minimal because any two classes
have a distinguishing suffix and must therefore reach different states in every DFA.

Write $[u]$ for the action of $u$ on this DFA. Every state is reached by some prefix
$\alpha$, and suffixes $\gamma$ distinguish states. Hence
\[
 [u]=[v]\quad\Longleftrightarrow\quad
 \bigl(\alpha u\gamma\in L\ \Longleftrightarrow\ \alpha v\gamma\in L\bigr)
 \quad\text{for all }\alpha,\gamma .
\]
Multiply actions in reading order, so $[u][v]=[uv]$. The finitely many actions,
with identity $e$ given by the empty word, form the \textbf{syntactic monoid}.
Write $g_0=[0]$ and $g_1=[1]$. If both are permutations, their inverses are positive
powers of them and every word acts invertibly. The monoid is then a group $H$,
called the \textbf{syntactic group}, and $L$ is a \textbf{group language}.
In this convention $g_1g_0^{-1}$ means read $1$, then undo the action of $0$.

An instructive comparison is a measure-only automaton. Each letter acts by a measurement
with discarded outcome, $\rho\mapsto\sum_iP_i\rho P_i$, where the $P_i$ are orthogonal
projections summing to $I$. A second application has no further effect, since
$P_iP_j=0$ for $i\ne j$ and $P_i^2=P_i$. Thus consecutive copies of a letter have
the same action as one copy, or $g_a^2=g_a$. This is \emph{literal idempotence}.
With an isolated cutpoint (an acceptance threshold separated from every acceptance
probability by a uniform positive gap), this model recognizes exactly the literally
idempotent piecewise testable languages~\cite{comin2014}. Piecewise testability means
that a Boolean combination of tests for fixed subsequences decides membership.

For a reversible CSQA, the constraint instead concerns one letter \emph{relative}
to the other. Compare even parity with divisibility of the number of ones by three.
In both minimal automata $g_0=e$ and $g_1$ is a permutation. In the first, $g_1$ is a
flip. In the second, it is a three-cycle. The following theorem explains why the
switch can implement the first action and, under its hypotheses, excludes the second.

\begin{theorem}[Reversible letter updates]\label{thm:reversible}
Consider either of the following settings.

\begin{enumerate}
\item The machine is probe-decoupled. The promised alphabet can be arbitrary.
\item The machine has full probe access. There exist representatives $b_0=(U_0,V_0)$ and
$b_1=(U_1,V_1)$ of the two labels such that $R=(V_0U_0)^\dagger(V_1U_1)$ satisfies
$R^2=e^{i\theta}I$ for some real $\theta$. The alphabet $\Tpair$ has such representatives, for
example $(I,I)$ and $(X,Y)$, for which $R=YX=-iZ$ and $R^2=-I$.
\end{enumerate}

In either setting a language is recognized by a unitary CSQA with positive margin exactly when it
is a group language satisfying
\[
(g_1g_0^{-1})^2=e.
\]

Every language satisfying this condition has a zero-error probe-decoupled unitary CSQA.
\end{theorem}
\begin{proof}
\textbf{Why the condition is necessary.} Choose one block of each label, using
representatives that satisfy the stated condition in the full-space case. Let $M_0,M_1$ be their
unitaries on the space accessible to the machine. On the full space these are the two switches
followed by $W$. Reading $1$ and undoing $0$ puts $M_1$ on the right, since matrices
act rightmost first. The common update cancels, leaving
\[
B=M_0^{-1}M_1=Z_G\otimes R\otimes I_Q.
\]

On the reduced space $G,Q$, equation~\eqref{eq:reduced} gives $B=Z_G\otimes I_Q$. Hence $B^2$
is a scalar multiple of $I$ of modulus one in either setting.

Two facts link this matrix relation to the language. We measure matrix differences
in the \emph{operator norm} $\|B\|_\infty=\max_{\|v\|_2=1}\|Bv\|_2$.

First, a finite-dimensional unitary $M$ has a positive power arbitrarily close to
$I$. All powers lie in the compact set of unitaries, so for any tolerance two
powers $M^a,M^b$ with $a<b$ are closer than that tolerance. Multiplying by
$M^{-a}$ preserves their distance and gives $I,M^{b-a}$.

Second, replacing a word's unitary $S$ by $T$ changes any acceptance probability
by at most $\|S-T\|_\infty$. For unit vectors $u,v$, the difference of the two
projectors has trace zero and rank at most two. Their trace distance obeys
\[
 d_{\rm tr}(|u\rangle\langle u|,|v\rangle\langle v|)^2
 =1-|\langle u|v\rangle|^2\le \|u-v\|_2^2 .
\]
The possible nonzero eigenvalues of the difference are opposite, and the trace
of its square is $2(1-|\langle u|v\rangle|^2)$. This proves the equality
by~\eqref{eq:trace-distance}. For the inequality, subtract its left side from its
right side to obtain $|1-\langle u|v\rangle|^2$. Take $u=S|\psi\rangle$ and
$v=T|\psi\rangle$, then average over a pure-state decomposition for a mixed input.
Multiplying both matrices by the same prefix and suffix unitaries preserves their
norm difference. A global phase on either matrix leaves its action on states unchanged.

By Theorem~\ref{thm:regular} the syntactic monoid is finite. For either letter $x$, choose a
positive power $M_x^k$ within $\delta/2$ of the identity. No context can distinguish $x^k$ from the
empty word, since distinguishability would require a gap of at least $2\delta$. Thus $g_x^k=e$.
Both generators are invertible, so their products form a group. This part uses only unitarity
and therefore applies to full probe access on every promised alphabet. It recovers the group
restriction for machines with unitary letters and a single final measurement
\cite{moore2000,brodsky2002}. The condition on $R$ enters the next step.

The inverse $M_0^{-1}$ need not itself be a letter. To approximate it by a word,
choose $k$ as above for $M_0$. Then $k-1$ zeros approximate the inverse. The word
$u=10^{k-1}$ has matrix $S=M_0^{k-1}M_1=M_0^k B$, whence
\[
 \|S-B\|_\infty<\delta/2,\qquad
 \|S^2-B^2\|_\infty
 =\|S(S-B)+(S-B)B\|_\infty<\delta .
\]
Since $B^2$ acts as the identity on states, no context distinguishes $u^2$ from the
empty word. In the group, $g_0^k=e$ holds exactly. Thus $[u]=g_1g_0^{-1}$ and $[u]^2=e$.

\textbf{How to build the machine.} Use a basis state $|g\rangle$ for each group element. Right
multiplication $P_t|g\rangle=|gt\rangle$ is a permutation of this basis. Since matrices act
rightmost first, $P_aP_b=P_{ba}$. Put $h=g_1g_0^{-1}$, so $g_1=h g_0$. We want each block to apply
either $P_{g_0}$ or $P_{g_0}P_h=P_{g_1}$. In both cases below, start at $|e\rangle$
and accept on the span of $\{|g\rangle:g\in F_L\}$, where $F_L=\{[w]:w\in L\}$.
Membership depends only on $[w]$ by taking both contexts empty.

If $h=e$, both letters have the same action. Hold the control in $|0\rangle$ and implement
$P_{g_0}$ on $Q$. Otherwise right multiplication by $h$ pairs every element $g$ with $gh$ and swaps
the two, since $h^2=e$. Label the pairs by $j$ and choose one representative $t_j$ per pair.
Identify the two vectors
\[
\frac{|t_j\rangle+|t_j h\rangle}{\sqrt2}\longleftrightarrow |0\rangle|j\rangle,
\qquad
\frac{|t_j\rangle-|t_j h\rangle}{\sqrt2}\longleftrightarrow |1\rangle|j\rangle.
\]

Call this change of coordinates $V$. The symmetric vector has eigenvalue $+1$ under the swap and
the antisymmetric vector has eigenvalue $-1$. Thus $VP_hV^\dagger=Z_G\otimes I_Q$, exactly the
action already supplied by an anticommuting pair. Use $W=VP_{g_0}V^\dagger$ and apply the same
coordinate change to the initial state and acceptance test. By induction on the letters,
the state after $w$ is $V|[w]\rangle$, so the answer is exact.
\end{proof}

\begin{corollary}[Abelian groups]\label{cor:abelian}
Suppose a unitary CSQA recognizes a language with positive margin under either hypothesis of
Theorem~\ref{thm:reversible}. If its syntactic group $H$ is abelian (all elements commute),
membership depends only on the length modulo the order of $g_0$ and the parity of the ones.
In particular, no such machine recognizes the strings with a multiple of $p$ ones for $p\ge3$.
\end{corollary}
\begin{proof}
Put $h=g_1g_0^{-1}$. Each letter $x$ acts as $h^x g_0$, so a word of length $m$ acts as
$g_0^m h^{\sum_j x_j}$. The least positive $k$ with $g_0^k=e$ is the order of $g_0$, and
$h^2=e$ by Theorem~\ref{thm:reversible}. For counting ones modulo $p$, the minimal DFA
has one state per residue, $g_0=e$ and $g_1$ is a $p$-cycle. Thus $h^2\ne e$ for $p\ge3$.
\end{proof}

\textbf{Why probe access matters.} Let the probe consist of a qubit and a three-level register, and
let $T$ cycle its three basis states. Take the alphabet to consist of $(I,I)$ and $(X\otimes I_3,Z\otimes T)$. The
second pair anticommutes. Start the control in $|0\rangle$, the three-level register in its zero
state, and take $W=I$. Every anticommuting pair advances that register once. A binary
measurement projects onto its zero state and accepts exactly when the number of such
pairs is divisible by three. Here $R^2=-I_2\otimes T^2$ is nonscalar, so the alphabet
falls outside the full-space hypothesis of Theorem~\ref{thm:reversible}.

\section{Memory for group word problems}\label{sec:memory}

We measure memory by the dimension of the registers accessible to the machine.
A $D$-dimensional register fits in $\lceil\log_2 D\rceil$ qubits. When we give
the dimension of $Q$ alone, we count the auxiliary register separately from the
control and probe.

For a finite group $H$ generated by the letter actions, its \textbf{word problem} asks whether the
product of the letters equals $e$. For example, on a regular pentagon, a word in rotations and
reflections is accepted when the final symmetry fixes every vertex. There are ten possible
symmetries. To see why exact recognition must remember which symmetry has been reached, append a
word that undoes a particular one. The resulting product equals $e$ only for that starting
symmetry.

A unitary \textbf{anti-representation} $\psi$ assigns a unitary matrix to each group element,
with $\psi(e)=I$ and $\psi(ab)=\psi(b)\psi(a)$. The reversed order lets a machine read $a$
first and $b$ second. If $h=g_1g_0^{-1}$ has order two, $\psi(h)^2=I$, so its eigenvalues
belong to $\{+1,-1\}$. Let $m_+,m_-$ be their eigenspace dimensions. A subspace is
\emph{invariant} under a matrix if applying the matrix takes its vectors back into that subspace.

\begin{theorem}[Representation and exact dimension]\label{thm:representation}

Let $H$ be a finite group generated by $g_0,g_1$ and suppose $h=g_1g_0^{-1}$ has order two.
Part 1 concerns a prescribed anti-representation $\psi$. Part 2 concerns every machine
that answers the word problem, regardless of how it stores the product.

\begin{enumerate}
\item The prescribed matrices $\psi(g_0),\psi(g_1)$ can be implemented exactly by a
probe-decoupled unitary CSQA on an invariant subspace of $G\otimes Q$ precisely
when $\dim Q\ge\max(m_+,m_-)$. They fill the whole space precisely when $m_+=m_-=\dim Q$.
\item A zero-error CSQA for the word problem requires $\dim(G\otimes Q)\ge |H|$ in the
probe-decoupled model and $\dim(G\otimes P\otimes Q)\ge |H|$ in the full-space model, even with
resets. The construction of Theorem~\ref{thm:reversible} attains the probe-decoupled bound.
\end{enumerate}
\end{theorem}
\begin{proof}
If $V$ embeds the representation space isometrically into the memory (so $V^\dagger V=I$),
implementing both letters means $WV=V\psi(g_0)$ and $W(Z_G\otimes I_Q)V=V\psi(g_1)$.
The first equality also gives $W^\dagger V=V\psi(g_0)^\dagger$. Substitution in the second gives
$(Z_G\otimes I_Q)V=V\psi(h)$. On $G\otimes Q$, the relative switch action has exactly $\dim Q$ dimensions of
each sign. Every vector of the desired positive eigenspace must fit in the positive sector, and
likewise for the negative sector. Conversely, fit the two eigenspaces there by an isometry, then
extend the matrix $\psi(g_0)$ to a unitary on the entire memory by acting as identity on the unused
dimensions. On the chosen subspace $W(Z_G\otimes I_Q)$ realizes $\psi(g_0)\psi(h)=\psi(g_1)$. For
example, multiplicities $(1,2)$ fit with $\dim Q=2$, leaving one positive direction unused. This
construction prescribes the group action only on the chosen subspace.

For the dimension bound, the \emph{support} of a state is the span of its eigenvectors with
positive eigenvalue. Fix a physical representative for each letter. For each $g$ choose a
prefix that reaches $g$ and a suffix representing
$g^{-1}$. Such words exist because the group is finite and generated by the two letters. The state
$\rho_g$ after the prefix may be mixed. The suffix followed by the final measurement defines one
effect $E_g$ on the state at the end of the prefix. It accepts $\rho_g$ with probability one and
accepts any $\rho_{g'}$, $g'\ne g$, with probability zero. To see what this implies for a mixed state, write it as a weighted sum of projectors
onto orthonormal eigenvectors with positive weights. Each individual acceptance probability
is in $[0,1]$. Their average can be one or zero only if all of them equal that endpoint.
Thus the support of $\rho_g$ lies in the eigenvalue-one space of $E_g$ and the support of
$\rho_{g'}$ in its kernel. These spaces are orthogonal. We need at least one dimension for
each $g$. For a probe-decoupled machine this argument uses the reduced states on $G,Q$ because the
promised switches factor across the probe. For a full-space machine it uses all three registers.
\end{proof}

\subsection{When two independent memories suffice}\label{sub:independent}

Take the group $\mathbb Z_p\times\mathbb Z_2$, with $p$ an odd prime. Both letters
increment the first counter modulo $p$. Only $1$ toggles the second. A word is accepted
if its length is divisible by $p$ and its label parity is even. The control already
stores parity. For length, we need only test whether the residue is zero. We can
tolerate nonorthogonal states for different residues if this test has small error.

\paragraph*{A fingerprint for length.}
A fingerprint here is a state that returns to its initial value at multiples of $p$
and has small overlap with the initial state at other times. Fix $0<\varepsilon<1/2$.
Put $\omega=e^{2\pi i/p}$ and choose $t$ integers
$k_1,\ldots,k_t$ modulo $p$. Prepare the uniform state
$|\phi\rangle=t^{-1/2}\sum_{\ell=1}^t|\ell\rangle$ and let
$U|\ell\rangle=\omega^{k_\ell}|\ell\rangle$. After $j$ applications of $U$ the squared overlap with the
initial fingerprint is
\[
a(j)=\left|\frac{1}{t}\sum_{\ell=1}^t\omega^{jk_\ell}\right|^2.
\]

For a pentagon, choosing all five frequencies gives $a(0)=1$ and $a(j)=0$ for $j=1,2,3,4$ because
the five roots of unity sum to zero. At large $p$ we can use fewer frequencies if we allow a small
positive error.

Sample the frequencies independently and uniformly modulo $p$. For each $j\not\equiv0\pmod p$, multiplication by $j$ permutes the residues. Thus each
summand averages to the mean of all $p$th roots of unity, which is zero. Its real and
imaginary parts lie in $[-1,1]$. If $a(j)>\varepsilon$, at least one
of their empirical means has absolute value above $\sqrt{\varepsilon/2}$. For either real variable $X$ and any $u>0$, bound $e^{uX}$ by the line through
its endpoint values at $-1,1$. Taking means and using $\mathbb E X=0$ gives
$\mathbb E e^{uX}\le (e^u+e^{-u})/2\le e^{u^2/2}$ (compare the power series).
Independence gives $\mathbb E e^{u\sum_\ell X_\ell}\le e^{tu^2/2}$. On the event
$\sum_\ell X_\ell\ge tu$ the exponential is at least $e^{tu^2}$, so that tail has probability
at most $e^{-tu^2/2}$ for $u>0$. Apply the same argument to $-X$.
Summing over the four tails at $u=\sqrt{\varepsilon/2}$ and the $p-1$ nonzero residues bounds the
probability of any failure by $4(p-1)e^{-t\varepsilon/4}$. With
$t=\lceil4\ln(8p)/\varepsilon\rceil$ this is less than one, so a single fixed list works for all
lengths. The list is chosen once when designing the machine. This is the cyclic fingerprint method of Ambainis--Freivalds~\cite{ambainis1998} and
Ambainis--Nahimovs~\cite{ambainis2009}.

\paragraph*{Combining the two tests.}
Use $W=I_G\otimes U$ and initialize in $|+\rangle\otimes|\phi\rangle$. After $m$
letters, the control holds the parity and the auxiliary register holds $U^m|\phi\rangle$.
Projection onto the initial state accepts with probability $a(m)$ for even parity and
zero for odd parity. For fixed $0<\varepsilon<1/2$ this uses $\dim Q=O(\log p)$.
Exact probe-decoupled recognition requires $\dim Q\ge p$ by Theorem~\ref{thm:representation},
since the group has $2p$ elements and the relative action toggles the second counter.
With full probe access the same theorem bounds the total dimension $2d\dim Q$ from below by $2p$.
The classical lower bound in Theorem~\ref{thm:dihedral} applies here as well.
Its proof uses only all-zero words, on which both languages test length modulo $p$.

The qualification about probe access matters. For example, take a probe
$\mathbb C^2\otimes\mathbb C^p$ and let $T$ cyclically shift the second register.
Use just two blocks, $(I_{2p},I_2\otimes T)$ for $0$ and
$(X\otimes I_p,Z\otimes T)$ for $1$. Both orders of either block advance the
second register by one. Starting this register at zero and the control in
$|+\rangle$, take $W=I$. A final test for residue zero and control plus
recognizes the language exactly with $\dim Q=1$. The length counter is now
part of the probe.

\subsection{When the control must interact with memory}\label{sub:dihedral}

Let $p\ge3$ be odd. Let $r$ rotate a regular $p$-gon by one vertex and let $s$ reflect it. The \textbf{dihedral group}
$D_{2p}$ consists of $p$ rotations $r^j$ and $p$ reflections $sr^j$. The rules $r^p=s^2=e$ and
$srs=r^{-1}$ express the fact that a reflection reverses the direction of rotation.
Assign $0$ the element $r$ and $1$ the element $sr$. The relative element is
$(sr)r^{-1}=s$, so Theorem~\ref{thm:reversible} permits exact recognition.
Write $L_p$ for the resulting identity language. The strings $01$
and $10$ both have length two and odd parity. Their group products are $r(sr)=s$ and $(sr)r=sr^2$.
Appending $01$ returns the first product to the identity and the second to $r^{-2}$. Remembering
length and parity separately loses information that a suffix can test.

\begin{lemma}[Product transitions on the dihedral word problem]\label{lem:product}

For odd $p\ge3$, a probe-decoupled unitary CSQA with $W=W_G\otimes W_Q$ recognizing $L_p$ with
margin $\delta>0$ must satisfy $p\le\pi/\arcsin\delta$. The bound allows an arbitrary initial
state on the two registers and an arbitrary joint final effect. At margin $1/3$ (error at most
$1/6$) it excludes every odd $p\ge11$. At error at most $1/3$ (margin $1/6$) it excludes
every odd $p\ge19$.
\end{lemma}
\begin{proof}
Write $U=W_G$, $B=UZ_G$. On words of length $n$ the auxiliary transition is always $W_Q^n$. The words
\[
w_k=0^k1\,0^{p-1-k}1\,0^{p-1},\qquad 0\le k<p,
\]
have equal length $2p$. Their value is
$r^k s r^{p-k}s r^p=r^{2k}$, using $s r^a s=r^{-a}$. Appending $w_{(-k)\bmod p}$ distinguishes $w_k$
from every $w_\ell$ with $\ell\ne k$ because $p$ is odd. The difference in acceptance is at least
$2\delta$. For any joint initial state, the change in the expectation of an effect under two
unitaries $V,V'$ is at most $\|V-V'\|_\infty$, as proved in Theorem~\ref{thm:reversible}.
The common suffix cancels. Tensoring the difference of the control actions with the same unitary
$W_Q^{2p}$ preserves its operator norm.

Reading the letters of $w_k$ from left to right gives the control matrix
\[
 U^{p-1}BU^{p-1-k}BU^k=C\,U^{-k}BU^k,\qquad C=U^{p-1}BU^{p-1}.
\]
The common unitary $C$ also cancels in the norm. In a basis with
$U=\operatorname{diag}(e^{i\alpha},e^{i\beta})$, put $\phi=\beta-\alpha$. Then
\[
 U^{-k}BU^k=
 \begin{pmatrix}B_{11}&e^{ik\phi}B_{12}\\e^{-ik\phi}B_{21}&B_{22}\end{pmatrix}.
\]
Subtract the matrices for $k$ and $\ell$. The diagonal vanishes, and the two
off-diagonal entries have the same modulus because $|B_{12}|=|B_{21}|$ by unitarity.
The operator norm is this common modulus, so
\[
 2\delta\le |B_{12}|\,|e^{ik\phi}-e^{i\ell\phi}|\le |e^{ik\phi}-e^{i\ell\phi}|.
\]
A chord of length $2\delta$ subtends angle $2\arcsin\delta$. Disjoint open arcs of
radius $\arcsin\delta$ around them have total length at most $2\pi$. Dividing by the length of one arc gives
$p\le\pi/\arcsin\delta$.
\end{proof}

On all-zero words, $L_p$ asks whether the length is divisible by $p$.
The minimal deterministic automaton for this unary language has $p$
states, since a suffix of zeros can distinguish any two residues.
For a measure-once quantum automaton, which starts in a pure state,
applies unitary steps and measures only at the end, the bound of
Bertoni, Mereghetti and Palano~\cite{bertoni2006} therefore gives
dimension $\Omega(\log p)$ at fixed positive margin.

Ablayev et al.~\cite{ablayev2005} proved a related width lower bound
for quantum branching programs. Citing that work, Khadiev, Khadieva
and Knop~\cite[Lemma~9 of the preprint]{khadiev2023} state the
$\Omega(\log p)$ bound explicitly for counting ones modulo $p$.
Their programs read each bit once in a prescribed order. The width is
the dimension of the quantum state space. A measure-once length counter
gives such a program on $2p$ bits in the same dimension. Apply the
counter's unitary on each one and the identity on each zero. The final
state is exactly the state reached after as many steps as there are ones.

Part~2 below extends the logarithmic lower bound to an arbitrary quantum
channel applied at each step, including updates that reset memory.

\begin{theorem}[Dihedral memory bounds]\label{thm:dihedral}
Fix an odd prime $p$. On the ten-gate alphabet $\Tpair$, the following bounds hold for the
identity language $L_p$.
\begin{enumerate}
\item For $0<\varepsilon<1/2$ there is a probe-decoupled unitary CSQA with
$\dim Q=O((\log p)/\varepsilon)$. It accepts identity inputs with certainty and accepts each
other input with probability at most $\varepsilon$.
\item Every CSQA with general quantum updates recognizing $L_p$ with margin $\delta>0$ needs
accessible dimension $D\ge\log p/\log(\pi/\delta)$. Here $D=2\dim Q$ in the probe-decoupled
model and $D=2d\dim Q$ with full access to a probe of dimension $d$.
\item Exact probe-decoupled recognition requires $\dim Q\ge p$. Classical memory with any
positive uniform margin requires at least $p$ joint classical states.
\end{enumerate}
\end{theorem}
\begin{proof}
\textbf{Part 1. Adapting the dihedral construction.}
Use the fingerprint $U,|\phi\rangle$ from Section~\ref{sub:independent}. In Mercer's
construction~\cite[Lemma~6.6]{mercer2007}, two copies of the fingerprint space rotate in
opposite directions. A reflection exchanges them. The matrices are
\[
 D_r=\begin{pmatrix}U^{-1}&0\\0&U\end{pmatrix},\qquad
 D_s=X\otimes I_t=\begin{pmatrix}0&I_t\\ I_t&0\end{pmatrix}.
\]
Indeed $D_r^p=D_s^2=I$ and $D_sD_rD_s=D_r^{-1}$. In the anti-representation
convention, $0$ acts by $D_r$ and $1$ by $D_rD_s$, since $1$ represents $sr$.

To implement these two matrices, use $J=H_2\otimes I_t$ to change coordinates.
Since $H_2 X H_2^\dagger=Z$, the switch supplies $F=JD_sJ^\dagger$ on $G,Q$.
The fixed update $W=JD_rJ^\dagger$ then gives $WF=JD_rD_sJ^\dagger$, as required.
Prepare $|\Phi\rangle=J(|0\rangle\otimes|\phi\rangle)$ and project onto this state
at the end. In the original coordinates every reflection moves the first copy to
the second, so it has acceptance zero. A rotation $r^j$ stays in the first copy,
where acceptance is $|\langle\phi|U^{-j}|\phi\rangle|^2=a(j)$. Thus the identity
is accepted with certainty and every other group element with probability at most
$\varepsilon$.

\textbf{Part 2. A dimension lower bound with arbitrary quantum updates.}
On an input consisting entirely of $(I,I)$ blocks the product after $n$ blocks
is $r^n$. Thus the machine must distinguish multiples of $p$ from every other
residue. Write $\mathcal E$ for its single-step channel on the accessible
$D$-dimensional space, $\rho_0$ for the initial state, and $E$ for acceptance.

A general channel may erase information. We will first isolate a sequence of
states on which it acts periodically. We then reproduce the acceptance
probabilities on this sequence by one unitary of dimension at most $D$.
Counting the distinguishable powers of that unitary will give the bound.

We need just one state that repeats after $p$ steps and retains the acceptance gap.
Average the states at lengths divisible by $p$. Shifting the average by $p$ steps
cancels every term except the two endpoints,
\[
 \sigma_N=\frac1N\sum_{n=0}^{N-1}\mathcal E^{np}(\rho_0),\qquad
 \mathcal E^p(\sigma_N)-\sigma_N
 =\frac{\mathcal E^{Np}(\rho_0)-\rho_0}{N}.
\]
The set of states is compact, so some subsequence converges to a state $\sigma$.
The right-hand side tends to zero because both states in the numerator are bounded.
By continuity $\mathcal E^p(\sigma)=\sigma$. For each residue $j$, measuring
$\mathcal E^j(\sigma_N)$ averages the acceptance probabilities at lengths $np+j$.
All these lengths have the same correct answer. Passing to the same subsequence gives
\[
 \mathrm{Tr}[E\,\mathcal E^j(\sigma)]\quad
 \begin{cases}
 \ge 1/2+\delta &\text{if }j=0,\\
 \le 1/2-\delta &\text{if }1\le j<p .
 \end{cases}
\]

How can a channel with resets behave as a reversible clock? On the span of
$\sigma,\allowbreak\mathcal E(\sigma),\allowbreak\ldots,\mathcal E^{p-1}(\sigma)$, the map $\mathcal E^p$ is the
identity. Since $z^p-1$ has no repeated roots, $\mathcal E$ on this span is diagonalizable with
$p$th roots of unity as eigenvalues. The span therefore lies in the \textbf{peripheral space},
the span of all matrices $X$ satisfying $\mathcal E(X)=\lambda X$ for some $|\lambda|=1$.

We use the following structure theorem of Wolf and Pérez-García~\cite[Theorem~8]{wolf2010}.
In the statement, $\oplus$ denotes a direct sum of mutually orthogonal subspaces,
so a direct sum of matrices is simply a block diagonal matrix. For a finite-dimensional
CPTP map the underlying vector space splits as
$\mathcal H_{\rm t}\oplus\bigoplus_k(\mathcal K_k\otimes\mathcal T_k)$. In these coordinates
every peripheral matrix has form $0\oplus\bigoplus_k x_k\otimes\tau_k$. The zero is on
$\mathcal H_{\rm t}$ and each $\tau_k$ is a fixed state on $\mathcal T_k$. There is a permutation
$\nu$ with $\dim\mathcal K_{\nu(k)}=\dim\mathcal K_k$ and a unitary
$V_k:\mathcal K_{\nu(k)}\to\mathcal K_k$ such that the new $k$th matrix is
$V_k x_{\nu(k)} V_k^\dagger$. For example, a channel might rotate a clock and reset a second
register to $\tau$ at every step. Only the clock changes in the surviving states $x\otimes\tau$.

Write $\sigma=0\oplus\bigoplus_k x_k\otimes\tau_k$. The block diagonal matrix
$\widetilde\sigma=\bigoplus_k x_k$ is positive of trace one (take the partial trace of each
block). On $\bigoplus_k\mathcal K_k$ define one unitary $V$ by mapping sector $\nu(k)$ to
sector $k$ using $V_k$. Its dimension is $D'=\sum_k\dim\mathcal K_k\le D$. To recover the
original experiment, a channel $\mathcal R$ measures the sector, appends $\tau_k$ there and
embeds the result in the original space. Thus $\mathcal R(V^j\widetilde\sigma(V^j)^\dagger)
=\mathcal E^j(\sigma)$ for every $j$. Running $\mathcal R$ and then measuring $E$ defines an
effect $\widetilde E$ on the smaller space, just as a suffix defined an effect in
Theorem~\ref{thm:regular}. In particular,
\[
\mathrm{Tr}[E\,\mathcal E^j(\sigma)]
=\mathrm{Tr}[\widetilde E\,V^j\widetilde\sigma(V^j)^\dagger].
\]

For distinct residues $j,\ell$ between $0$ and $p-1$, append $p-j$ zero blocks
to both prefixes. The two residues become $0$ and $(\ell-j)\bmod p$, so the
acceptance probabilities differ by at least $2\delta$. Applying the unitary-distance
bound from Theorem~\ref{thm:reversible} to the same compressed state and effect gives
\[
  2\delta\le\|V^{p-j}V^j-V^{p-j}V^\ell\|_\infty
  =\|V^j-V^\ell\|_\infty .
\]
In an eigenbasis of $V$ this norm is the largest chord distance
in the coordinates $e^{ij\theta_a}$ and $e^{i\ell\theta_a}$, where the eigenvalues of $V$ are
$e^{i\theta_a}$. In at least one coordinate the shorter arc between the two points has length
at least its chord length, hence at least $2\delta$. Around each of the $p$ points
$(j\theta_1,\ldots,j\theta_{D'})$ modulo $2\pi$, take an open arc of radius $\delta$
in each coordinate. Any two resulting boxes are disjoint in at least one coordinate.
Each has volume $(2\delta)^{D'}$ in the product of $D'$ circles. Comparing volumes
gives
\[
p(2\delta)^{D'}\le(2\pi)^{D'},\qquad D\ge D'\ge\frac{\log p}{\log(\pi/\delta)}.
\]

For an automaton that already has unitary letter actions, Mercer
\cite[Theorem~6.7]{mercer2007} gives a same-size reduction for the cyclic
word problem to an automaton with a finite cyclic transition group.
Here we start from a channel that may reset registers. We reproduce
only the periodic orbit needed for the lower bound.

Bianchi, Mereghetti and Palano~\cite[Theorems~8 and~12]{bianchi2014} give related lower bounds for automata whose
sequence of measurement outcomes is read by a classical automaton. General mixed-state packing,
as in Li and Qiu~\cite[Theorem~9]{li2016}, counts
degrees of freedom of a density matrix. Here the periodic orbit lets us count at most $D$
eigenphases.

\textbf{Part 3. Exact and classical memory.} The group has $2p$ elements, so
Theorem~\ref{thm:representation} gives the zero-error bound. For classical memory let $M$ act
on column vectors of state probabilities on the all-zero input. Its entries are nonnegative
and its columns sum to one. The averaging argument of part 2 gives a probability vector $s$
with $M^p s=s$. Moreover $Ms\ne s$, since acceptance differs by at least $2\delta$ at residues
$0$ and $1$. On the span of the orbit of $s$, $M$ is diagonalizable with $p$th roots of unity
as eigenvalues. If they were all $1$, $Ms$ would equal $s$. Thus there is an eigenvalue
$\lambda\ne1$ with $\lambda^p=1$. Since $p$ is prime, its first $p$ powers are distinct.

The transpose $P=M^{\mathsf T}$ has the same eigenvalues and its rows sum to one. Take a nonzero
vector $v$ with $Pv=\lambda v$, and choose $i$ where $|v_i|$ is maximal. The convex combination
$\sum_j P_{ij}v_j=\lambda v_i$ lies on the boundary of the disk of radius $|v_i|$. Equality
in the triangle inequality forces $v_j=\lambda v_i$ whenever $P_{ij}>0$. Each such $j$ also maximizes the modulus.
Starting at $i$, repeat the argument along any path of positive transition probabilities
for $p-1$ steps. The visited entries are
$v_i,\lambda v_i,\ldots,\lambda^{p-1}v_i$, all distinct. Hence there are at least $p$ classical
states. This recovers the classical unary bound~\cite{ambainis1998,mpp2001}.
\end{proof}

At fixed $0<\varepsilon<1/2$ and fixed probe dimension the upper and
lower bounds on quantum dimension are both of order $\log p$.
Counting physical memory, this gives $O(\log\log p)$ qubits versus
$\Omega(\log p)$ classical bits when both machines use a switch.
Since the lower bound used only a repeated zero block, it applies to
any fixed quantum channel with a final binary test for divisibility of
the length by $p$.

\paragraph*{What if the margin can shrink?}
A two-state quantum automaton suffices for the unary divisibility
test when the margin may depend on $p$~\cite[Theorem~3.1]{mpp2001}.
In fact, for the entire polygon language $L_p$ the best margin of a
probe-decoupled unitary machine with just its control qubit has order
$p^{-2}$ for odd $p\ge3$.

Use the two sectors from part~1 with $t=1$ and $U=e^{2\pi i/p}$.
Before the Hadamard change of basis, start in
$v=(\sqrt3/2,1/2)^{\mathsf T}$. A rotation $r^j$ returns to the
initial ray with probability
\[
  \left|\tfrac34 e^{-2\pi i j/p}+\tfrac14 e^{2\pi i j/p}\right|^2
  =1-\tfrac34\sin^2(2\pi j/p).
\]
Since $p$ is odd, the largest value for $j\ne0\bmod p$ is
$1-\tfrac34\sin^2(\pi/p)$. A reflection exchanges the sectors,
so its return amplitude has modulus at most $\sqrt3/2$. Put
$b=\max\{3/4,1-\tfrac34\sin^2(\pi/p)\}$. The effect
$|v\rangle\langle v|/(1+b)$ gives margin $(1-b)/(2(1+b))$.

For the converse, restrict to zero blocks. In the eigenbasis of the
one-qubit update, only the off-diagonal entries change. Thus acceptance
at length $n$ has form $a+B\cos(n\theta+\gamma)$, where $\theta$ is
the difference of the eigenphases. We have $|B|\le1/2$, since varying
the relative phase freely still gives probabilities in $[0,1]$.
Among $1,e^{i\theta},\ldots,e^{i(p-1)\theta}$ two points are at arc
distance at most $2\pi/p$, giving a difference of indices $1\le j<p$.
The acceptance at length $p$ exceeds the average at $p-j,p+j$ by at
least $2\delta$. The cosine addition rule bounds this difference by
$|B|(1-\cos(j\theta))\le\sin^2(\pi/p)$, proving the upper bound.

\textbf{A finite example.} For $p=4999$ the list of 22 frequencies in
Appendix~\ref{app:witnesses} gives $a(j)<0.331993<1/3$ for $1\le j<4999$.
The auxiliary dimension is 22 and the accessible dimension is 44,
including the control. At this error the classical lower bound is 4999
states. The dimension bound in part 2 alone gives only $D\ge3$ here.
Exact probe-decoupled recognition requires $\dim Q\ge4999$.

\subsection{Dependence on the error probability}

\begin{corollary}[Small two-sided error]\label{cor:small-error}
Suppose a fixed quantum channel on a space of dimension $D$ is iterated
once per input letter and a final binary measurement decides whether the
length is divisible by $p$. For $1/p\le\varepsilon<1/16$, worst-case error at most $\varepsilon$ implies, for an absolute constant $c>0$,
\[
                 D\ge c\frac{\log p}{\varepsilon\log(1/\varepsilon)} .
\]
This holds for both word problems by restriction to all-zero inputs.
\end{corollary}
\begin{proof}
Use the periodic-state construction of Theorem~\ref{thm:dihedral}, part 2.
Write $\rho=\widetilde\sigma$ and $E=\widetilde E$ for the compressed state
and effect. We have $\tr(E\rho)\ge1-\varepsilon$ and
$\tr(EV^j\rho V^{-j})\le\varepsilon$ for $1\le j<p$.
Set $A=\sqrt\rho$ and $B_j=V^j\sqrt\rho$. For
the matrix inner product $\langle A,B\rangle=\tr(A^\dagger B)$ denote
its norm by $\|\cdot\|_2$. Splitting $I=E+(I-E)$ and applying
Cauchy--Schwarz to each part gives
\[
\begin{aligned}
 |\tr(V^j\rho)|&=|\tr(A^\dagger B_j)|\\
 &\le \|\sqrt E A\|_2\|\sqrt E B_j\|_2
   +\|\sqrt{I-E}A\|_2\|\sqrt{I-E}B_j\|_2
 \le 2\sqrt\varepsilon .
\end{aligned}
\]
Indeed, the second factor in the first product and the first factor in
the second are at most $\sqrt\varepsilon$. The others are at most one.

Form the $p\times p$ matrix $K_{j\ell}=\tr(V^{j-\ell}\rho)$ for
$0\le j,\ell<p$. In an eigenbasis of $V$ it has entries
$\sum_a\rho_{aa}e^{i(j-\ell)\theta_a}$. Each summand is a nonnegative
multiple of a rank-one matrix. Thus $K$ is positive, has rank at most
$D$ and has unit diagonal. Negative differences give conjugate entries.
The entrywise real part $(K+\overline K)/2$ has rank at most $2D$
and off-diagonal entries of magnitude at most $\eta=2\sqrt\varepsilon$.

Alon's rank bound~\cite[Theorem~2.1]{alon2009} states that a real
matrix of this size with unit diagonal and off-diagonal entries bounded
in magnitude by $1/\sqrt p\le\eta<1/2$ has rank at least a constant
times $\log p/(\eta^2\log(1/\eta))$. Our $\eta$ lies in this interval.
Substitution gives the claim.
\end{proof}

For smaller errors the same argument gives a useful elementary bound.
Cauchy--Schwarz on the nonzero eigenvalues yields
\[
 D\ge\operatorname{rank}K\ge\frac{(\tr K)^2}{\tr(K^2)}
 \ge\frac p{1+4(p-1)\varepsilon}.
\]
In particular $D$ is at least $p/5$ for $\varepsilon<1/p$.

\subsection{How well can classical control of order decide these languages?}

Return to the query comparison of Section~\ref{sec:parity}, with no
memory bound on the competitor. Write $\beta=2p^*-1$ for any
promised sign alphabet containing both labels.
Let $s_n$ denote the best worst-case success at length $n$ for the
language being considered.

\paragraph*{Two counters.}
If $p\nmid n$, every word is rejected and $s_n=1$. If $p\mid n$,
the length condition is already satisfied. Membership is even parity
of \emph{all} $n$ labels, so Theorem~\ref{thm:xor} and
Corollary~\ref{cor:infinite} give $s_n=(1+\beta^n)/2$.
Here we use the empty product $1$ when $n=0$, so the empty word is accepted.

\paragraph*{Dihedral language.}
For odd $p\ge3$, at length $2m$ restrict the input to words
$x_1 1\, x_2 1\cdots x_m 1$ with $m$ free bits. Since $01$ gives
$r(sr)=s$ and $11$ gives $(sr)^2=e$, the product is $s^{m-\sum_i x_i}$.
A decision on these words therefore computes parity up to a known
output flip. Choose a fixed known representative of every constant
position. A tester can simulate such calls internally whenever they
are requested, even if it interleaves them with the unknown calls.
Hence $s_{2m}\le(1+\beta^m)/2$.

At odd length $p+2t$, start with $x_0 0^{p-1}$, whose product is
$s^{x_0}$, then append $t$ words $x_i 1$. This gives
$s_{p+2t}\le(1+\beta^{t+1})/2$. Both dihedral estimates are upper bounds.
At odd lengths below $p$ the language is empty. Indeed, writing the
running product as $s^a r^b$, reading $x$ sends the integer exponent
$b$ to $1+(-1)^x b$. Before reducing modulo $p$ we have $|b|\le n$
and $b\equiv n\bmod 2$. At odd $n<p$ this excludes any multiple of $p$.

For example, when $p=11$ and $n=44$, the two-counter bias is
$\beta^{44}$ and the dihedral bias is at most $\beta^{22}$.
The difference comes from the number of free positions in the
two encodings.

\paragraph*{The first unresolved length.}
For odd $p\ge3$ the only accepted word at length two is $11$,
so this decision is the AND of two hidden bits. The reduction above
gives $s_2\le p^*$. For a lower bound, test the two bits independently
with optimal one-pair testers and take the AND of the reports.
On $11$ this succeeds with probability at least $(p^*)^2$. On any
other word it suffices to report one specified zero correctly, so
success is at least $p^*$.

We can reduce this imbalance by sometimes accepting without regard to
the reports. Put $t=p^*(1-p^*)$. With probability $1/(1+t)$ use
the AND rule, and with the remaining probability $t/(1+t)$ accept.
On $11$ the guarantee becomes $((p^*)^2+t)/(1+t)=p^*/(1+t)$.
On each other word it is at least $p^*/(1+t)$ as well.
A fair guess is always possible, so
\begin{equation}\label{eq:and}
 \max\left\{\frac12,\frac{p^*}{1+p^*(1-p^*)}\right\}
    \le s_2\le p^* .
\end{equation}
These bounds apply to every sign alphabet with both labels.

\section{Group word problems with general phase promises}\label{sec:more}

For the original two-gate promise the control supplies a sign, so
the relative action squares to the identity. In a more general
promise, $UV$ can equal $zVU$ for a complex phase $z$. The switch
then applies $\operatorname{diag}(1,z)$ to the control, as follows
by substituting in the formula of Section~\ref{sec:model}. We allow
$k\ge2$ gates and ask which phases an exact machine needs when it
has no further access to the probe and its updates are unitary.

\subsection{The spectrum required for zero error}

A $k$-gate switch has a control basis indexed by the $k!$ permutations.
In branch $\pi$ the probe meets the gates in the order
$\pi(1),\ldots,\pi(k)$~\cite{araujo2014,renner2021}. We consider a binary
promise. For every tuple of label $x$, the product in order $\pi$ must
be the product in reference order $1,\ldots,k$ times a phase depending
only on $\pi,x$. Thus the probe factors out. Let $D_x$ be the diagonal
matrix of these phases, with entry one for the reference order. Put
$B=D_0^\dagger D_1$. Absorb $D_0$ into the free unitary update so
the letters on the accessible memory are
\[
           M_0=U,\qquad M_1=U(B\otimes I_Q).
\]
Here $U$ is an arbitrary unitary on the control and auxiliary register.

\begin{theorem}[Exact word problems for a switch on $k$ gates]\label{thm:factorial}
Let $H$ be a finite group generated by $g_0,g_1$. Put $h=g_1g_0^{-1}$
and let $n$ be the order of $h$. Allow any finite auxiliary dimension.
\begin{enumerate}
\item For a given phase promise, the identity language of $H$ admits an
exact probe-decoupled unitary machine if and only if $B$ has among its
eigenvalues all of
\[
            c,\ c\omega,\ldots,c\omega^{n-1},
 \qquad |c|=1,\quad \omega=e^{2\pi i/n}
\]
for some $c$.
\item If the promise and probe dimension may be chosen, such a machine
exists exactly when $n\le k!$.
\end{enumerate}
\end{theorem}
\begin{proof}
\textbf{Why the entire set of roots is necessary.}
For each $g\in H$ let $S_g$ be the span of the supports of the states
reached by all words of product $g$. Every $g$ occurs because the group
is finite and generated by the two letters. The suffix that undoes $g$
accepts every state in the defining family for $S_g$ with certainty
and rejects the other families with certainty. By the support argument
in Theorem~\ref{thm:representation}, the spaces $S_g$ are mutually orthogonal.

Appending $x$ gives $M_x S_g\subseteq S_{gg_x}$. Since $M_x$ is unitary,
dimensions cannot decrease along this map. Repeating $x$ eventually
returns to $g$, so all inclusions along the cycle are equalities.
Consequently $\widetilde B=M_0^{-1}M_1=B\otimes I_Q$ maps $S_g$ onto
$S_{gh}$. On the invariant direct sum $\bigoplus_{j=0}^{n-1}S_{h^j}$
let $J$ act by $\omega^j$ on the $j$th summand. Moving forward one
summand multiplies this phase by $\omega$, including the return to
$S_e$. Thus $J\widetilde B J^\dagger=\omega\widetilde B$ on this sum.
Conjugation preserves eigenvalues. Starting with any one eigenvalue
$c$ of the restriction gives the entire list. Tensoring $B$ with
an identity adds no distinct eigenvalues.

\textbf{How to use the roots.}
On the space with basis $|g\rangle$, right multiplication by $h$
consists of $|H|/n$ cycles of length $n$. On a cycle starting at $g$,
the vectors $\sum_{j=0}^{n-1}\omega^{-tj}|gh^j\rangle$ have eigenvalues
$\omega^t$ for $0\le t<n$. Taking $\dim Q=|H|/n$ gives enough
multiplicity to match eigenvectors by an isometry $V$ satisfying
$(B\otimes I_Q)V=cVP_h$. Prescribe $UV=VP_{g_0}$ and extend unitarily
on the unused space. Then $M_1V=cVP_{g_1}$. Starting at $V|e\rangle$
and testing for this ray accepts precisely the identity, since the
extra scalar phase does not affect the measurement.

\textbf{Choosing the promise.}
The control has only $k!$ basis vectors, proving necessity in part 2.
For $n=1$ the control can be ignored. Otherwise take identities for
label zero. For label one adapt the factorial construction of
Araújo, Costa and Brukner~\cite[Appendix~A]{araujo2014} with a root of
order $n$. Require
\[
     U_iU_j=\omega^{(j-1)!}U_jU_i\qquad (i<j).
\]
For an explicit realization take a probe with basis $|a\rangle$ for
$a\in(\mathbb Z/n)^k$. If $e_i$ increments coordinate $i$, set
\[
 U_i|a\rangle=\omega^{\sum_{j>i}(j-1)!\,a_j}|a+e_i\rangle .
\]
Each gate permutes basis vectors with phases. Applying $U_j$ before
$U_i$ increases the exponent for $U_i$ by $(j-1)!$ when $i<j$, proving
the relation. In an order $\pi$ let $b_j$ count smaller indices placed
after $j$. Moving each gate to its place shows that the phase relative
to the reference order is $\omega^{\sum_j b_j(j-1)!}$. Inserting $j$
successively into the order of $1,\ldots,j-1$ lets $b_j$ range
independently from zero to $j-1$. At stage $j$ the previous interval
of length $(j-1)!$ is repeated in $j$ consecutive translates.
By induction the final sums cover $0,\ldots,k!-1$. Reducing modulo $n\le k!$ therefore
gives every required phase.
\end{proof}

\paragraph*{Two limitations of the criterion.}
Fixing the probe dimension $d$ imposes an additional constraint.
Every order has the same determinant, so $D_x^d=I$ and $B^d=I$.
Thus exact recognition requires $n\mid d$. In fact this divisibility
also holds with positive margin. In the necessity proof of
Theorem~\ref{thm:reversible} choose $M_0^a$ within $\delta/d$ of $I$.
Then $g_0^a=e$, and the matrix of $10^{a-1}$ is within $\delta/d$
of $B\otimes I_Q$. Expanding the difference of the $d$th powers
as a telescoping sum gives distance less than $\delta$ from $I$,
forcing $h^d=e$. Thus three gates in dimension four cannot count
ones modulo three with positive margin.

When the dimension is free, even two gates allow the order of $h$
to be arbitrarily large at positive margin. The reason is that
for positive margin it suffices to send the initial state to distinct
rays, while exact recognition required mutually orthogonal spaces.

\subsection{A sufficient condition for positive margin}

Projective representations also occur in Remscrim's work on
two-way quantum automata for word problems~\cite[Section~3.3 of the
preprint]{remscrim}. Our machine scans the word once, and the switch
restricts the relative action of its letters.

Call a family of unitaries $\psi(g)$ a \emph{projective anti-representation}
if $\psi(a)\psi(b)$ equals $\psi(ba)$ up to a scalar of modulus one.
It is \emph{faithful} if $\psi(g)$ is scalar only for $g=e$.
Write $\operatorname{spec}(B)$ for the set of eigenvalues of $B$.

\begin{proposition}\label{prop:margin}
Let $H$ be a nontrivial finite group as in Theorem~\ref{thm:factorial}.
For a given phase promise, suppose a faithful projective
anti-representation satisfies
$\operatorname{spec}(\psi(h))\subseteq c\,\operatorname{spec}(B)$
for one phase $c$. A probe-decoupled unitary machine then recognizes
the identity language with positive margin.
\end{proposition}
\begin{proof}
Choose $Q$ large enough to embed each $c\lambda$-eigenspace of
$\psi(h)$ in the $\lambda$-eigenspace of $B\otimes I_Q$. The resulting
isometry $V$ satisfies $(B\otimes I_Q)V=c^{-1}V\psi(h)$.
Prescribe $UV=V\psi(g_0)$ and extend unitarily. Up to phases the two
letters now act as $\psi(g_0)$ and $\psi(g_0)\psi(h)$, the latter
representing $hg_0=g_1$.

For $g\ne e$ the eigenspaces of $\psi(g)$ are proper subspaces.
Their finite union over all such $g$ cannot cover the whole space.
For instance, a randomly chosen unit vector has probability zero of
lying in any given proper subspace. Choose a unit vector $v$ outside
the union. Equality in Cauchy--Schwarz would make $v$ an eigenvector,
so $b=\max_{g\ne e}|\langle v|\psi(g)v\rangle|^2<1$.
Start at $Vv$ and use the effect $|Vv\rangle\langle Vv|/(1+b)$.
The identity is accepted with probability $1/(1+b)$ and every other
element with probability at most $b/(1+b)$.
\end{proof}

\paragraph*{Two gates and a single control qubit.}
For any $n\ge2$ take identities for zero. For one take the clock
$|j\rangle\mapsto\zeta^j|j\rangle$ and the shift
$|j\rangle\mapsto|j+1\bmod n\rangle$, where $\zeta=e^{2\pi i/n}$.
In the two orders their relative phase gives $B=\operatorname{diag}(1,\zeta)$.
Starting in $|+\rangle$ with the identity update, the return probability
after $m$ ones is $\cos^2(\pi m/n)$. Taking $b=\cos^2(\pi/n)$ in
the preceding measurement recognizes divisibility by $n$ with positive
margin and $\dim Q=1$. Here $h$ has order $n$. The probe dimension is
$n$ and the phases need not be signs, so for $n>2$ this example lies outside the sign promise of
Theorem~\ref{thm:reversible}.

The same idea covers finite rotation groups in three dimensions when
$h\ne e$. To see why, a rotation by angle $\theta$ around a unit axis
$a$ acts on the Pauli matrices by conjugation with
$R=\cos(\theta/2)I-i\sin(\theta/2)\sigma_a$. Expanding
$R\sigma_bR^\dagger$ by the Pauli identity in Section~\ref{sub:strict}
rotates $b$ to
$b\cos\theta+(a\times b)\sin\theta+a(a\cdot b)(1-\cos\theta)$.
Two unitaries inducing the same rotation differ by a scalar, since
a matrix commuting with $X$ and $Z$ is scalar. Choosing a lift of
each inverse rotation therefore gives a faithful projective
anti-representation. For $h$ of order $n$ the eigenvalue ratio is a
primitive $n$th root. Use that root in the clock above. The two
eigenvalues then fit the two control directions with $\dim Q=1$.
This applies, for example, to the rotation groups of the tetrahedron,
cube and icosahedron with two distinct generators.

\section{Conclusions and open questions}\label{sec:questions}

For a fixed alphabet the one-block optimum determines the optimal parity
guarantee at every length. A circuit choosing its calls classically gains
nothing on parity by working on several unfinished blocks. For promised
qubit pairs a switch can instead store parity exactly on one qubit.
What the machine can do with a sequence of such signs depends on how
it updates its memory. In particular, the relative letter operation
controls reversible recognition, while a reset permits ordinary
finite-state processing.

\paragraph*{Fixed probe dimension.}
For prescribed $k,d$, which binary group languages admit a positive
margin for some phase promise? A criterion stated directly in terms of
the syntactic group and its accepting subset would clarify what replaces
the zero-error spectral condition. Proposition~\ref{prop:margin} gives
a sufficient condition for identity languages.

\paragraph*{Beyond parity.}
At length two, deciding the dihedral language amounts to AND. For
the ten-gate alphabet $\Tpair$, what is the exact value of $s_2$
in~\eqref{eq:and}? Can a joint test outperform every
strategy that tests the two pairs separately and then processes their
outcomes? Even this small case would clarify how much the proof of
Theorem~\ref{thm:xor} owes to the multiplicative form of the parity score.

\section*{Data and code availability}
The \href{https://github.com/carlocomin/causal-switch-quantum-automata}{GitHub repository}
contains the \LaTeX{} source and the three Python programs described
in Appendix~\ref{app:witnesses}. The scripts, package requirements
and reference outputs in the ancillary files match those in the
cited revision~\cite{cominCSQAcode}. All proofs are in the text.

\section*{Use of AI Tools}
ChatGPT-Astra and Claude-Opus assisted with developing proofs, designing
computational checks, searching the literature, and editing the manuscript.
The author set the research direction and the conjectures, checked all
results and proofs, and takes full responsibility for the results.

\appendix
\section{Exact discrimination with an unknown probe}\label{sec:unknown-probe}

The commutation promise compares $VU$ and $UV$ through the two signs $+1$ and $-1$. We now ask
which relations a single switch can distinguish exactly when the incoming probe state is unknown.
The two classes may be any nonempty sets of unitary pairs in dimension $d$. The input to the
switch is a product of the unknown probe and the prepared control and memory. We specify which
registers are accessible \emph{at the switch output}. If the probe is discarded at that point,
the measurement has effect $E_{GQ}\otimes I_P$ on the named wires. If a joint operation can
first transfer probe information to $G,Q$, that is full access even when the last detector
reads only the control.

\begin{theorem}[Exact single-pair discrimination on an unknown probe]\label{thm:unknown-probe}

A single switch is used with an arbitrary unknown pure probe $|\psi\rangle$. The experimenter
may choose a fixed initial state $\rho_{GQ}$ of the control and auxiliary memory, independent of
the probe, and a fixed final binary measurement. Such a choice gives exact success for every
probe and pair precisely under the following conditions.

\begin{enumerate}
\item If only $G,Q$ are measured, there is a fixed complex number $c$ with $|c|=1$ such that
$VU=c\,UV$ on YES pairs and $VU=-c\,UV$ on NO pairs.
\item If $G,P,Q$ may be measured together, there is a fixed unitary $K$ on $P$ such that
$(VU)(UV)^\dagger=K$ on YES pairs and $(VU)(UV)^\dagger=-K$ on NO pairs.
\end{enumerate}
\end{theorem}
\begin{proof}
Perfectly distinguishable states have orthogonal supports, as in Theorem~\ref{thm:representation}.
Decompose $\rho_{GQ}$ into pure states. Acceptance probabilities are convex averages of numbers
between zero and one. If an average equals an endpoint, every component of positive weight has that
same value. Fix one such component and write it as
$|0\rangle|\alpha_0\rangle+|1\rangle|\alpha_1\rangle$. Let $p_i=\|\alpha_i\|^2$, so $p_0+p_1=1$.
Use $L=VU$ and $R=UV$ for the two branch operations of a YES pair and $L',R'$
for those of a NO pair. Write $|u_i\rangle=|i\rangle|\alpha_i\rangle$ on $G,Q$.
The vectors are orthogonal with squared norms $p_i$. Grouping the registers in order
$G,Q,P$, the two possible outputs are
\[
 \begin{aligned}
 |\Psi\rangle&=|u_0\rangle\otimes L|\psi\rangle+|u_1\rangle\otimes R|\psi\rangle,\\
 |\Psi'\rangle&=|u_0\rangle\otimes L'|\psi'\rangle+|u_1\rangle\otimes R'|\psi'\rangle .
 \end{aligned}
\]
The two probes may be chosen independently because one measurement has to succeed
for every pair and every probe.

\textbf{If the probe is discarded.} After tracing out the probe, the state is
\[
 |u_0\rangle\langle u_0|+|u_1\rangle\langle u_1|
 +\gamma |u_0\rangle\langle u_1|+\overline\gamma |u_1\rangle\langle u_0|,
 \qquad \gamma=\langle\psi|R^\dagger L|\psi\rangle .
\]
The two outgoing probe vectors have norm one, so $|\gamma|\le1$. For the NO pair use $\gamma'$
and its own probe. Orthogonal supports give zero trace for the product of the states. Using
$\langle u_i|u_j\rangle=0$ for $i\ne j$ gives
\[
0=p_0^2+p_1^2+2p_0p_1\operatorname{Re}(\overline\gamma\gamma')\ge(p_0-p_1)^2.
\]

Equality forces $p_0=p_1=1/2$ and $\overline\gamma\gamma'=-1$. Fixing one NO pair and probe
therefore forces the same unit-modulus value $c$ for every YES pair and probe. Fixing a YES partner
gives $-c$ throughout NO. In the YES case the unit vector $R^\dagger L|\psi\rangle$ has inner
product $c$ of modulus one with $|\psi\rangle$. Equality in Cauchy--Schwarz forces
$R^\dagger L|\psi\rangle=c|\psi\rangle$ for every $|\psi\rangle$. The NO case gives $-c$.
Hence $L=\pm c R$. Conversely, starting the control in $|+\rangle$ produces control
states proportional to $c|0\rangle+|1\rangle$ and $-c|0\rangle+|1\rangle$. They are orthogonal, so
a fixed measurement suffices.

\textbf{If the probe is measured.} The inner product of the full NO and YES outputs is
$\langle\psi'|(p_0 L'^\dagger L+p_1 R'^\dagger R)|\psi\rangle$.
It vanishes for every independent choice of the two vectors exactly when all matrix entries
vanish, giving
\[
p_0 L'^\dagger L+p_1 R'^\dagger R=0.
\]

The two matrices multiplied by $p_0,p_1$ are unitary and have norm one, so equality requires
$p_0=p_1=1/2$. Multiply on the left by $L'$ and on the right by $R^\dagger$ to obtain
$LR^\dagger=-L'R'^\dagger$. Fixing a partner in the opposite nonempty class makes $LR^\dagger$ the
same $K$ for every YES pair and $-K$ for every NO pair.

Conversely, given $K$, prepare $|+\rangle$ and apply $K^\dagger$ to the outgoing probe only on control branch $0$. If
$L=sKR$, where $s=+1$ for YES and $s=-1$ for NO, the two branches now contain the same probe state
$R|\psi\rangle$ with relative sign $s$. The plus/minus measurement reveals the answer. This
conditional unitary can be absorbed into the final joint measurement. For a stream,
use it as the fixed update and postpone the measurement. Each corrected switch acts as
$\operatorname{diag}(s,1)\otimes R$ on $G,P$, so the relative signs multiply.

\end{proof}

For a concrete nonscalar example let $R_z(\theta)=\exp(-i\theta Z/2)$. Take $U=R_z(\theta)$, $V=X$,
with $\theta=\pi/2$ or $-\pi/2$. Since $XZ X=-Z$, one has $(VU)(UV)^\dagger=e^{i\theta Z}=\pm iZ$.
Conjugating both gates by another $z$-rotation $R=R_z(\alpha)$ preserves $K=iZ$ because
$RZR^\dagger=Z$. Here $K$ is nonscalar, so condition 2 holds and condition 1 fails.

\section{Finite witnesses and reproducibility}\label{app:witnesses}

\paragraph*{Dihedral example.}

The dihedral example in Section~\ref{sub:dihedral} uses the following 22 frequencies for $p=4999$.
\[
\begin{aligned}
&4252,\ 3184,\ 2555,\ 1348,\ 1538,\ 204,\ 376,\ 82,\\
&876,\ 4065,\ 3246,\ 4562,\ 2517,\ 3032,\ 4852,\\
&3646,\ 3160,\ 2717,\ 2799,\ 4674,\ 1386,\ 4078 .
\end{aligned}
\]

For all $1\le j<4999$, interval evaluation of $a(j)$ in
Section~\ref{sub:independent} gives $a(j)<0.331993$. Reflections move the
state to the other copy of the register and have acceptance zero.

\paragraph*{Reproducing the calculations.}
Open the \href{https://github.com/carlocomin/causal-switch-quantum-automata/tree/07a30f0e307ea4e5bc60a7083ac5c3534698cc26/anc}{\texttt{anc/} directory
at revision \texttt{07a30f0e307e}} or save the ancillary files in one
directory. Install the packages listed in \texttt{requirements.txt}.
Run these commands from that directory with Python assertions enabled.

\begin{itemize}
\item \texttt{python exact\_checks.py} checks the one-qubit example,
the dihedral encodings, two nonunitary parity examples, the trace
identities in Proposition~\ref{prop:strict}, the bound at 500 pairs,
the AND calculation in~\eqref{eq:and} and all permutations in the
factorial construction through six gates.
\item \texttt{python check\_certificates.py} verifies the word and probe
examples and bounds all 4998 rotation probabilities with rational arithmetic.
\item \texttt{python verify\_all.py} simulates the automata and tests
the two-block history matrices. It checks all 64 edges and 24 leaves
for each of two priors, including one with unequal class weights and
no slot symmetry. It also checks the control-noise recurrence.
\end{itemize}

The programs test specific instances. The proofs of the general
claims are independent of these calculations.

\hypersetup{urlcolor=black}
\setlength{\bibsep}{.6em plus 1pt minus 1pt}
\phantomsection

\end{document}